\documentclass[a4paper,11pt]{article}

\usepackage{jheppub}
\usepackage{empheq,mathtools}
\usepackage{amsmath,amsfonts,amssymb}
\usepackage{mathrsfs}
\usepackage{xcolor}
\usepackage{graphicx}
\graphicspath{{figures/}}
\usepackage{subfig}
\usepackage{float}
\usepackage[english]{babel}
\usepackage{booktabs}

\usepackage{tikz}
\usetikzlibrary{arrows,arrows.meta,bending}

\usepackage{listings}
\lstdefinelanguage{Singular}{
	basicstyle = \footnotesize\ttfamily,
	morekeywords = [1]{ring,ideal,poly,matrix,int},
	morekeywords = [2]{groebner,slimgb,kbase,reduce,coeffs,option,trace,inverse,power},
	keywordstyle = [1]{\color{blue}},
	keywordstyle = [2]{\color{red}},
	sensitive = true,
	morecomment = [l]{//},
	breaklines = true,
	columns = flexible,
	literate = {matrix.}{matrix.}7,
	xleftmargin=-25pt,
}
\usepackage{array}
\newcolumntype{C}[1]{>{\centering\let\newline\\\arraybackslash\hspace{0pt}}m{#1}}

\makeatletter
\def\@fpheader{\relax}
\makeatother

\newcommand{\CC}{\mathbb C}
\newcommand{\QQ}{\mathbb Q}
\newcommand{\ZZ}{\mathbb Z}
\newcommand{\NN}{\mathbb N}
\newcommand{\Tr}{\operatorname{Tr}}
\newcommand{\tr}{\operatorname{tr}}

\newcommand{\ie}{\emph{i.e.}}
\newcommand{\eg}{\emph{e.g.}}

\newcommand{\AdS}{\mathrm{AdS}}
\newcommand{\Riemann}{\Sigma_\mathrm{g}}

\newcommand{\ma}[1]{\mathcal{#1}}
\newcommand{\mr}[1]{\mathrm{#1}}

\newcommand{\fm}{\mathfrak{m}}
\newcommand{\fn}{\mathfrak{n}}

\newcommand{\ft}{\mathfrak{t}}
\newcommand{\fq}{\mathfrak{q}}

\newcommand{\cG}{\mathcal{G}}
\newcommand{\cQ}{\mathcal{Q}}

\newcommand{\dd}{\mathrm{d}}
\newcommand{\ee}{\mathrm{e}}
\newcommand{\ii}{\mathrm{i}}

\DeclareMathOperator{\RE}{Re}

\newcommand{\red}[1]{\textcolor{red}{#1}}

\preprint{PCFT-26-105}

\title{\boldmath Topologically twisted index for ABJM theory\\ at finite $N$}

\author[a]{Federico Faedo,}
\author[b]{Kimyeong Lee,}
\author[a,c]{Jun Nian,}
\author[a]{Alessia Segati,}
\author[d,a]{Wenni Zheng}

\affiliation[a]{International Centre for Theoretical Physics Asia-Pacific (ICTP-AP),\\
University of Chinese Academy of Sciences, Beijing 100190, China}
\affiliation[b]{Beijing Institute of Mathematical Sciences and Applications (BIMSA),\\
Huaibei Town, Huairou District, Beijing 101408, China}
\affiliation[c]{Peng Huanwu Center for Fundamental Theory, Hefei, Anhui 230026, China}
\affiliation[d]{School of Physics and Shing-Tung Yau Center, Southeast University, Nanjing, 210096, China}

\emailAdd{federico.faedo@ucas.ac.cn}
\emailAdd{klee@bimsa.cn}
\emailAdd{nianjun@ucas.ac.cn}
\emailAdd{alessia.segati@ucas.ac.cn}
\emailAdd{wennizheng@seu.edu.cn}

\abstract{We study the topologically twisted index of three-dimensional ABJM theory at finite rank and Chern--Simons level $k=1$. The construction builds on the Bethe Ansatz formulation of the index and is carried out using two alternative methods, both relying on algebraic geometry techniques. The first approach is analytical and allows to recast the sum over the Bethe vacua into the trace of a specific matrix, whereas the second procedure requires the numerical resolution of the Bethe Ansatz equations, followed by a polynomial reconstruction algorithm. By making particular identifications among the magnetic fluxes and the chemical potentials, we determine the exact expression of the topologically twisted index for ABJM, for rank $N=2,\ldots,5$ and some fixed values of the flux. These indices are then compared with their large-$N$ counterparts. Finally, we present a holographic comparison between the Laurent expansion of the small-rank topologically twisted index as a function of its fugacity and the Bekenstein--Hawking entropy of the dual dyonic black hole in $\mathrm{AdS}_4 \times S^7$.}

\begin{document}
\maketitle
\flushbottom

\section{Introduction}

One of the major achievements of string theory over the past decades has been to provide a microscopic explanation of black hole entropy. The first result in this direction was obtained for asymptotically flat black holes in the seminal work by Strominger and Vafa~\cite{Strominger:1996sh} and further results were later obtained for asymptotically AdS black holes, relying on the use of supersymmetric indices through the AdS/CFT correspondence. The entropy of static magnetically charged $\AdS_4$ black holes was recovered using the topologically twisted index (TTI) on $S^2\times S^1$~\cite{Benini:2015noa}: its large-$N$ limit in ABJM theory~\cite{Aharony:2008ug} reproduces the entropy of a class of supersymmetric black holes, after extremization over chemical potentials~\cite{Benini:2015eyy}. By considering complex chemical potentials, the construction was extended to dyonic black holes~\cite{Benini:2016rke}. Analogous results for rotating electrically charged black holes have been achieved using the large-$N$ limit of the superconformal index (SCI), both in $\AdS_5$~\cite{Cabo-Bizet:2018ehj, Choi:2018hmj, Benini:2018ywd} and $\AdS_4$~\cite{Choi:2019zpz, Nian:2019pxj}, while higher-dimensional examples from a near-horizon perspective have been discussed in~\cite{David:2020ems}.

A key feature of both these indices is that they are protected by supersymmetry and invariant under continuous coupling deformations. Therefore, they can be computed exactly in the boundary theory and then used both to study the supergravity regime and to probe quantum effects in the bulk gravitational theory. For what concerns black holes, the large-$N$ limit of the index makes it possible to study their thermodynamics, but it hides their detailed structure. To fill this gap, in recent years, there has been growing interest in the study of superconformal field theories at finite rank. This line of research has developed along two main directions. On the one hand, the so-called {\it fortuity program}, initiated for $\ma N=4$ Super Yang--Mills in~\cite{Chang:2022mjp} after the first attempt of~\cite{Chang:2013fba}, aims to distinguish between black hole microstates and gravitons by means of the construction of BPS cohomology classes in the boundary field theory. States that remain BPS for all values of $N$ (the gravitons) are called monotone states, while black hole microstates, which will not be BPS anymore at some larger value of $N$, are called fortuitous~\cite{Chang:2024zqi}. In this context, more results in four dimensions have been obtained in~\cite{Choi:2022caq, Choi:2023znd, Budzik:2023vtr, Choi:2023vdm, deMelloKoch:2024pcs, Kim:2026mch, deMelloKoch:2026cvn} for $\ma N=4$ SYM and its BMN sector, in~\cite{Choi:2025pqr} for an $\ma N=1$ relevant deformation of $\ma N=4$ SYM and in~\cite{Choi:2026faq} for the conifold. In three dimensions, fortuity has been studied for a vector model~\cite{Kim:2025vup} and finally, last year, for ABJM theory~\cite{Belin:2025hsg, Behan:2025hbx, Behan:2026her, Belin:2026glc}. On the other hand, the computation of the superconformal index at finite rank can provide a means of determining whether its dominant contribution at a given charge comes from a gas of gravitons or from black hole microstates. For the SCI of $\ma N=4$ SYM, by expanding its unrefined version, it was shown~\cite{Murthy:2020scj, Agarwal:2020zwm} that there is a matching with the Bekenstein--Hawking entropy of the dual black hole even at small ranks, for large enough charges. Moreover, by turning on an extra chemical potential associated with a rotation, it is possible to observe the contribution to the index coming from gray galaxies~\cite{Kim:2023sig, Bajaj:2024utv, Amariti:2026lfc} even at relatively small rank~\cite{Deddo:2025jrg}. A finite-$N$ computation was also carried out for the SCI of ADHM~\cite{Hwang:2025hfs}, showing a behavior similar to $\ma N=4$ SYM.

In contrast, the small-rank regime of the topologically twisted index remains largely unexplored. In the case at hand, the TTI is the supersymmetric partition function of the topologically twisted theory on $S^2 \times S^1$, and it can be interpreted as the Witten index of the quantum mechanics obtained after the reduction of the three-dimensional theory on $S^2$ with a twist. Thus, there is not a clear mapping between the BPS states counted by the TTI in the 3d theory and the black hole microstates, making the gravitational interpretation of this partition function more subtle. Nevertheless, a finite~$N$ analysis of the topologically twisted index can still be of some interest, giving information about the structure of the partition function itself and shedding some light on the horizon of the $\AdS_4$ black hole dual to the reduced superconformal quantum mechanics.

Motivated by the above background and considerations, in the present paper we compute the topologically twisted index for ABJM at finite rank.
To this end, we employ the Bethe Ansatz formulation of the TTI, which recasts this computation as the sum of a given quantity over the solutions to a set of Bethe Ansatz equations (BAEs), the Bethe vacua. The principal obstacle in this direction is the non-linear nature of the BAEs, which makes an analytical resolution far from viable.
Algebraic geometry offers a way to circumvent this problem, allowing to compute the desired sum without solving the BAEs, at the cost of constructing the polynomial quotient ring associated with the latter and specific matrices that encode the contributions of the Bethe vacua. This strategy has been developed for integrable models~\cite{Jiang:2017phk,LykkeJacobsen:2018nhn,Bajnok:2020xoz,Jiang:2021krx,Bohm:2022ata,Hutsalyuk:2024saw} and applied to the computation of the topologically twisted index of certain three-dimensional supersymmetric gauge theories in~\cite{Closset:2023vos}.
Numerical algebraic geometry provides a second route when the previous approach becomes computationally too expensive. In particular, homotopy continuation is an efficient method for numerically solving systems of non-linear algebraic equations, as demonstrated in the context of scattering equations~\cite{Liu:2018brz}, integrable models~\cite{Hao:2013jqa} and in the study of the Bethe vacua of ADHM~\cite{Crew:2024fom} and $\ma{N}=4$ SYM~\cite{Eghrari:2026hhq} at finite rank. The numerical resolution is then followed by the derivation of the exact expression of the TTI by means of a rational-function ansatz and a suitable reconstruction algorithm.

With these methods, after performing an appropriate identification of the fugacities, we compute the TTI of ABJM for rank up to $N=5$. We then compare the plot of the real part of the logarithm of the index that we have computed with the expression found at large~$N$, both normalized by the rank of the gauge group. Finally, inspired by the analysis carried out for the superconformal index of $\ma N=4$ SYM, we present some comparisons between the Laurent expansion of the small-rank TTI as a function of its (complex) chemical potential and the Bekenstein--Hawking entropy of the dual dyonic black hole. Nevertheless, unlike for the SCI, there is no direct map between the BPS states counted by the TTI in the three-dimensional theory and the dual black hole microstates. This makes the reading of our results more subtle and worthy of further investigation.

\vspace{\baselineskip}

The paper is organized as follows. In section~\ref{sec:ReviewTTI} we briefly review the definition of the topologically twisted index for the ABJM theory, together with its properties and its Bethe Ansatz formulation.
The following two sections are devoted to the discussion of the methods applied to derive an exact expression of the ABJM index at finite rank and to the presentation of our results. In particular, in section~\ref{sec:grobner} we present an analytical prescription based on the construction of specific matrices in a given polynomial ring, and apply it to obtain the TTI for $N=2$. The cases $N=3,4,5$ are investigated in section~\ref{sec:homotopy} by numerically solving the BAEs and evaluating the TTI; these numerical data are then used to reconstruct the exact expression of the index.
In section~\ref{sec:comparison} we analyze these results, comparing them with their expressions in the large-$N$ limit and with the entropy of the dual dyonic black holes in eleven-dimensional supergravity.
We conclude with a discussion in section~\ref{sec:conclusion}.
Appendix~\ref{app:singular-code} contains a sample piece of code to illustrate the method discussed in section~\ref{sec:grobner}.

%%%%%%%%%%%%%%%%%%%%%%%%%%%%%%%%%%%%%%%%%%%%%%%%%%%%%%%%%%%%%%%%%%%%%%%%%%%
%%%%%%%%%%%%%%%%%%%%%%%%%%%%%%%%%%%%%%%%%%%%%%%%%%%%%%%%%%%%%%%%%%%%%%%%%%%
\section{Review of the topologically twisted index for ABJM theory}\label{sec:ReviewTTI}

A three-dimensional $\mathcal N=2$ theory can be placed on $\Riemann \times S^1$ preserving (some) supersymmetry by turning on an R-symmetry background that cancels the spin connection on the Riemann surface. This mechanism is known as partial topological twist on $ \Riemann $. If the theory also admits a continuous flavor symmetry, the R-symmetry can mix with Abelian subgroups of the flavor symmetry and there is an infinite family of twists obtained by turning on magnetic fluxes along these global symmetries. The supersymmetric partition function of the theory on $\Riemann \times S^1$ with this background defines the topologically twisted index (TTI) of the theory \cite{Benini:2015noa}:
\begin{equation}
 Z_{\Riemann \times S^1} (\Delta; \fn)  = \Tr_{\mathcal H}(-1)^F \ee^{-\beta\{Q,Q^\dagger\}} \ee^{\ii J_a \Delta_a},
 \label{eq:trace}
\end{equation}
where $J_a$ are the generators of the global symmetries, with associated chemical potentials $\Delta_a$ and fugacities $y_a=\ee^{\ii\Delta_a}$, and $Q$ is a supersymmetry generator preserved by the topological twist. The trace is taken over the Hilbert space $\ma H$ of states on the Riemann surface $\Riemann$ after the twist, which is parametrized by a collection of background magnetic fluxes $\fn_a$.

Localization reduces~\eqref{eq:trace} to a contour integral~\cite{Benini:2015noa,Benini:2016hjo,Closset:2016arn}
\begin{equation}
	Z(y; \fn) = \sum_{\mathfrak{m} \in \Gamma_{\mathfrak{h}}} \oint_{\mathcal{C}} Z_{\text{int}} (x, y; \fm; \fn)
\end{equation}
of a meromorphic form $Z_{\text{int}}$ of Cartan-valued complex variables $x$ summed over all magnetic fluxes $\fm$ in the co-lattice $\Gamma_{\mathfrak{h}}$ of the gauge group. The contour of integration $\ma C$ selects some of the residues of $Z_{\text{int}}$, that can be obtained applying the Jeffrey--Kirwan prescription. For additional details, we refer to \cite{Benini:2015noa}.

In many cases, such as the one that we consider, the magnetic fluxes $\fm$ can be resummed and the contour integral reduces to a sum over solutions to a particular set of equations, known as ``Bethe Ansatz Equations'' (BAEs).

\subsection{ABJM theory and its index}

The main focus of our work is the computation of the finite-rank TTI for the ABJM theory~\cite{Aharony:2008ug}, which is a three-dimensional $\ma N=6$ supersymmetric Chern--Simons-matter theory, with gauge group $\mr{U}(N)_k\times \mr{U}(N)_{-k}$, where $k$ stands for the Chern--Simons level. The matter transforms in bifundamental representations. In $\ma N=2$ notation, the matter content of the theory can be represented using the following quiver diagram
\begin{figure}[ht]
  \centering
  \begin{tikzpicture}[
			gauge/.style = {circle, draw, minimum size=1.1cm},
			arrow/.style = {-{>[bend,length=1.5mm,sep=1mm] >[bend,length=1.5mm]}}
		]

		\node[gauge] (N1) at (0,0) {$N_k$};
		\node[gauge] (N2) at (5,0) {$N_{-k}$};

		\draw[arrow] (N1) to[bend left=40] node[below, sloped] {$A_i$} (N2);
		\draw[arrow] (N2) to[bend left=40] node[above, sloped] {$B_j$} (N1);
	\end{tikzpicture}
\end{figure}
with $i,j=1,2$. Each arrow corresponds to a bifundamental chiral multiplet, and the superpotential of the theory is given by
\begin{equation}
 W=\Tr(A_1B_1A_2B_2-A_1B_2A_2B_1).
\end{equation}
It is worth noting that for $k=1,2$, which is the case we will focus on, the theory has a non-perturbative supersymmetry enhancement to $\ma N=8$ \cite{Aharony:2008ug, Benna:2009xd, Bashkirov:2010kz}.

In the $\ma N=2$ notation, there is a manifest $\mr{SU}(2)_A \times \mr{SU}(2)_B \times \mr{U}(1)_T \times \mr{U}(1)_R$ global symmetry: the first two factors act on the doublets $A_i$ and $B_j$, $\mr{U}(1)_T$ is the topological symmetry and $\mr{U}(1)_R$ is an R-symmetry.\footnote{We refer to \cite{Benini:2015eyy} for more details about the symmetries of the theory.} It is then convenient to introduce a new basis for the Cartan of the global symmetries \cite{Benini:2015eyy} and use these new symmetries to put the theory on $\Riemann \times S^1$ with a topological twist. For the sake of simplicity, in the present manuscript we focus on the case of a Riemann surface with genus $\mathrm{g}=0$, \ie\ a sphere (see~\cite{Benini:2016hjo,Closset:2016arn} for the analogous construction on $\Riemann \times S^1$). Thus, for the ABJM theory, the topologically twisted index takes the form \cite{Benini:2015eyy}
\begin{multline}
	Z = \frac{1}{(N!)^2} \sum_{\fm,\widetilde{\fm}\,\in\,\ZZ^N} \oint \prod_{i=1}^N \frac{\dd x_i}{2\pi\ii x_i} \, \frac{\dd\tilde{x}_i}{2\pi\ii \tilde{x}_i} \, x_i^{k\fm_i + \ft } \, \tilde{x}_i^{-k \widetilde{\fm}_i +\tilde{\ft}}
	\prod_{i\neq j}^N \bigg( 1 - \frac{x_i}{x_j} \bigg) \bigg( 1 - \frac{\tilde{x}_i}{\tilde{x}_j} \bigg) \\
	\times \prod_{i,j=1}^N \, \prod_{a=1,2} \bigg( \frac{x_i^\frac12 \tilde{x}_j^{-\frac12} y_a^\frac12}{1 - \frac{x_i}{\tilde x_j} y_a } \bigg)^{\fm_i - \widetilde{\fm}_j - \fn_a + 1}
	\prod _{b=3,4} \bigg( \frac{ \tilde{x}_j^\frac12 x_i^{-\frac12} y_b^\frac12}{1 - \frac{\tilde{x}_j}{x_i} y_b} \bigg)^{\widetilde{\fm}_j - \fm_i - \fn_b + 1} \,,
\end{multline}
where $\ft, \tilde{\ft}$ are parameters for the topological symmetry. The Jeffrey--Kirwan residue selects a contour in $(\mathbb{C}^*)^{2N}$. The integrand has no residues in the bulk and, following the JK prescription to select the poles (as discussed in \cite{Benini:2015noa}), the only residues to pick are the ones at the origin. The details of the construction, along with the physical interpretation of the different objects, are given in~\cite{Benini:2015eyy}. Here, we mention only that supersymmetry requires
\begin{equation}
  \label{eq:ABJMconstraints}
	\sum_{a=1}^4 \fn_a = 2 \,,  \qquad\quad  \prod_{a=1}^4 y_a = 1
\end{equation}
and that the index is non-vanishing only if $\ft + \tilde \ft = 0$. In particular, with $y_a=\ee^{\ii\Delta_a}$, we impose
\begin{equation}
  \label{branch:2pi}
	\sum_{a=1}^4 \Delta_a = 2\pi \,.
\end{equation}
Notice that the multiplicative condition in~\eqref{eq:ABJMconstraints} alone fixes the sum only modulo $2\pi$. However, as pointed out in \cite{Benini:2015eyy}, $\sum_a \Delta_a = 2\pi$ and $6\pi$ are equivalent, the cases $0$ and $8\pi$ correspond to $y_a=1$ and are singular, while in the case $4\pi$ there are no consistent solutions to the large-$N$ BAEs. Thus, to be able to connect our results with the large-$N$ analysis, we choose the branch in~\eqref{branch:2pi}.

Resumming the magnetic fluxes $(\fm,\tilde{\fm})$ and applying the JK prescription, the index can be rewritten as a sum over the inequivalent solutions to the Bethe Ansatz Equations as
\begin{equation}
  \label{TTI:BAE}
  Z = \prod_{a=1}^4 y_a^{-\frac{N^2 \fn_a}{2}} \sum_{\mathrm{BAE}} \frac{1}{\det \mathbb{B}} \frac{\prod_{i=1}^N x_i^{N+\ft} \tilde{x}_i^{N+\tilde{\ft}} \prod_{i \neq j} \left( 1- \frac{x_i}{x_j} \right) \left( 1-\frac{\tilde x_i}{\tilde x_j} \right)}{\prod_{i,j=1}^N \prod_{a=1,2} \left( \tilde x_j - y_a x_i \right)^{1-\fn_a} \prod_{b=3,4} \left( x_i - y_b \tilde x_j \right)^{1-\fn_b}} \, ,
\end{equation}
where the BAEs are
\begin{equation}
  \ee^{\ii B_i} = 1 \, , \qquad \ee^{\ii \tilde B_j} = 1
  \label{BAE=1}
\end{equation}
and
\begin{equation}
  \ee^{\ii B_i} = x_i^k \prod_{j=1}^N \frac{\left( 1-y_3 \frac{\tilde x_j}{x_i} \right)\left( 1-y_4 \frac{\tilde x_j}{x_i}\right)}{ \left( 1-y_1^{-1} \frac{\tilde x_j}{x_i} \right)\left( 1-y_2^{-1}\frac{\tilde x_j}{x_i} \right)} \, , \quad
  \ee^{\ii \tilde B_j} = \tilde x_j^k \prod_{i=1}^N \frac{\left( 1-y_3 \frac{\tilde x_j}{x_i} \right)\left( 1-y_4 \frac{\tilde x_j}{x_i}\right)}{ \left( 1-y_1^{-1} \frac{\tilde x_j}{x_i} \right)\left( 1-y_2^{-1}\frac{\tilde x_j}{x_i} \right)} \, .
  \label{BAE=def}
\end{equation}
The matrix $\mathbb{B}$ in \eqref{TTI:BAE} is given by
\begin{equation}
  \mathbb{B} = \frac{\partial \bigl( \ee^{\ii B_i}, \ee^{\ii \tilde B_i} \bigr)}{ \partial \bigl( \log x_j, \log \tilde x_j \bigr)} =
  \begin{pmatrix}
    x_j \dfrac{\partial \ee^{\ii B_i}}{\partial x_j} & \tilde x_j \dfrac{\partial \ee^{\ii B_i}}{\partial \tilde x_j} \\[1em]
    x_j \dfrac{\partial \ee^{\ii \tilde B_i}}{\partial x_j} & \tilde x_j \dfrac{\partial \ee^{\ii \tilde B_i}}{\partial \tilde x_j}
  \end{pmatrix}_{2N \times 2N} .
\end{equation}
At this point, some comments are in order. Firstly, the Vandermonde determinants $\prod_{i \neq j} (x_j-x_i)$ and $\prod_{i \neq j} (\tilde{x}_j-\tilde{x}_i)$ in~\eqref{TTI:BAE} select only the solutions to the Bethe Ansatz equations such that $x_i \neq x_j$ and $\tilde{x}_i \neq \tilde{x}_j$ for every $i \neq j$. These configurations are the only ones that contribute to the index and, for this reason, we will refer to them as the ``physical'' solutions.
Furthermore, both the topologically twisted index and the BAEs are invariant under permutations of the $x_i$ and $\tilde{x}_j$ separately, therefore the physical solutions organize into families with multiplicities of $(N!)^2$.
The index is also invariant under inversion of the fugacities $y_a \mapsto 1/y_a$, as observed in~\cite{Benini:2015eyy}.
In order to simplify the analysis, in the present manuscript we will consider only the case of Chern--Simons level $k=1$. In this configuration, using the invariance of the index under appropriate transformations, it is always possible to set the topological fluxes to zero, $\ft = \tilde{\ft} = 0$, as will be done in the rest of the paper.
For later use, we report that the product of the Bethe Ansatz Equations~\eqref{BAE=1} implies the relation
\begin{equation}
  \prod_{i=1}^N x_i^k = \prod_{j=1}^N \tilde x_j^k \, .
  \label{equal-prod}
\end{equation}
Finally, we point out that the BAEs do not depend on the background fluxes $\fn_a$, whereas the index does. Consequently, solving the algebraic problem once (for given $N$) yields an entire family of indices labeled by $\fn_a$. This separation will play a crucial role in both methods developed below.

\paragraph{Large-$N$ expression}

The large-$N$ limit of the topologically twisted index for ABJM was computed in \cite{Benini:2015eyy} and, for $k=1$, the real part of its logarithm gives
\begin{equation}
  \label{ReLogZ}
  \RE \log Z = - \frac{N^{3/2}}{3} \sqrt{2\Delta_1 \Delta_2 \Delta_3 \Delta_4} \sum_a \frac{\fn_a}{\Delta_a} \, .
\end{equation}
The goal of this work is the computation of the TTI of ABJM for small ranks. We use two different approaches and we obtain results up to rank $N=5$. We will comment on the relation of our results with the large-$N$ expression \eqref{ReLogZ} in section \ref{subsec:largeN}.

%%%%%%%%%%%%%%%%%%%%%%%%%%%%%%%%%%%%%%%%%%%%%%%%%%%%%%%%%%%%%%%%%%%%%%%%%%%
%%%%%%%%%%%%%%%%%%%%%%%%%%%%%%%%%%%%%%%%%%%%%%%%%%%%%%%%%%%%%%%%%%%%%%%%%%%
\section{Gr\"obner basis and companion matrix}
\label{sec:grobner}

The main goal of this work is the calculation of the topologically twisted index of the ABJM theory~\eqref{TTI:BAE}, which can be schematically written as
\begin{equation} \label{TTI:BAE-schem}
	Z = \Xi \, \sum_{\mathrm{BAE}} \frac{P(x_i,\tilde{x}_j)}{Q(x_i,\tilde{x}_j)} \,,  \qquad\quad  \text{with}  \qquad\quad  \Xi(y) = \prod_{a=1}^4 y_a^{-\frac{N^2 \fn_a}{2}} \,,
\end{equation}
where $P$ and $Q$ are polynomials and the sum runs over the solutions to the BAEs, a set of algebraic equations in the variables $x_i$ and $\tilde{x}_j$. In the present and next sections we discuss two possible ways to tackle this problem, both employing techniques of algebraic geometry.

The first method relies on the construction of specific matrices associated with the polynomials $P$ and $Q$, which have the property of encoding the entire information about the value assumed by $P$ and $Q$ at the roots of the BAEs. This prescription has the noteworthy capability of providing the expression of the index without the need to solve explicitly the BAEs, which is generally impossible to do analytically. This result is achieved by means of algebraic steps and well-established algorithms, but at the cost of computationally expensive calculations that might exceed the available resources.
The following exposition is based on the thorough overviews given in~\cite{Jiang:2017phk,Hutsalyuk:2024saw} and we refer the reader to~\cite{UAG:1998} for a more detailed mathematical discussion.

Consider the polynomial ring $\CC[z_1,\ldots,z_n]$ consisting of all the possible polynomials in the variables $z$ with complex coefficients,%
\footnote{The following construction also applies to the case of a generic field $\mathbb{K}$ with small modifications. We refer to~\cite{Jiang:2017phk,Closset:2023vos} for all the details.}
and the ideal $I$ generated by the set of polynomials $\{f_1,\ldots,f_k\}$, namely $I = \langle f_1,\ldots,f_k \rangle$. The basis $\{f_i\}$ is not unique and, indeed, it is always possible to find an alternative set of polynomials $\{f'_1,\ldots,f'_{k'}\}$ such that
\begin{equation}
	I = \langle f_1,\ldots,f_k \rangle = \langle f'_1,\ldots,f'_{k'} \rangle \,,
\end{equation}
where, in general, $k \neq k'$.
Given an ideal $I$, we define the quotient ring $V = \CC[z_1,\ldots,z_n]/I$, specified by the equivalence relation $p \sim q \; \iff \; p-q \in I$. Roughly speaking, the quotient ring $V$ is the space of the remainders obtained reducing all the polynomials $p \in \CC[z_1,\ldots,z_n]$ with respect to the basis~$\{f_i\}$. However, for a generic basis this reduction is not well-defined because the remainder is not unique.
Once a monomial ordering is chosen, a convenient basis is the so-called \emph{Gr\"obner basis} $G = \{g_1,\ldots,g_{k'}\}$, because the polynomial reduction of a generic polynomial $p$ with respect to this basis is proven to return a unique remainder~$r$
\begin{equation}
	p = r + \sum_{i=1}^{k'} a_i \, g_i \,,  \qquad\quad  a_i \in \CC[z_1,\ldots,z_n] \,.
\end{equation}
Adopting a Gr\"obner basis, the quotient ring $V$ is a well-defined ``space of remainders'' and can be spanned by a set of basis elements. Assuming that $V$ is finite-dimensional, a canonical choice for this basis is given by the set of \emph{standard monomials} $B = \{b_1,\ldots,b_d\}$, where $d = \dim_\CC(V)$, as defined in~\cite{UAG:1998}.
A remarkable result from algebraic geometry states that the number of solutions to the system of equations $f_1 = \ldots = f_k = 0$ equals the dimension of the quotient ring $V$, namely $|\mathcal{Z}(I)|=\dim_\CC(V)$, where $\mathcal{Z}(I)$ is the set of solutions to the system $f_i=0$.%
\footnote{More precisely, $|\mathcal{Z}(I)|\leq\dim_\CC(V)$, and equality occurs if and only if $I$ is a radical ideal.}

Let $G$ be the Gr\"obner basis of the ideal $I$ and $B$ be the canonical basis of the quotient ring $V$, for any polynomial $p$ we define the \emph{companion matrix} $M_p$ through the following prescription
\begin{equation}
	p\,b_i = r_i + \sum_{l=1}^{k'} a_l \, g_l  \qquad  \longrightarrow  \qquad  r_i = \sum_{j=1}^d \bigl[M_p\bigr]_{ij} \, b_j \,.
\end{equation}
In few words, multiply $p$ by an element $b_i \in B$, compute the polynomial reduction with respect to $G$ and expand the remainder $r_i \in V$ in the basis $B$.
The companion matrix satisfies $M_{p+q}=M_p+M_q$ and $M_{pq}=M_p M_q$, and, if $q$ is non-zero at every root $z_*\in\mathcal{Z}(I)$, the matrix $M_q$ is invertible and $M_{p/q} = M_p M_q^{-1}$.
A fundamental property of the companion matrix is that the values of the polynomial $p$ at every root $z_*$ correspond to the eigenvalues of the matrix $M_p$ and, in particular,
\begin{equation}
	\sum_{z_*\in\mathcal{Z}(I)} p(z_*) = \tr(M_p) \,.
\end{equation}

With this result at our disposal, the computation of the topologically twisted index as in~\eqref{TTI:BAE-schem} can be transformed into the equivalent problem of constructing the companion matrices associated with $P$ and $Q$ and taking the following trace
\begin{equation} \label{TTI:sum2trace}
	Z = \Xi \, \sum_{\mathrm{BAE}} \frac{P(x_i,\tilde{x}_j)}{Q(x_i,\tilde{x}_j)} = \Xi \, \tr\bigl(M_P M_Q^{-1}\bigr) \,.
\end{equation}
In this case, we work in the polynomial ring $\mathbb{K}[x_1,\ldots,x_N,\tilde{x}_1,\ldots,\tilde{x}_N]$, with $\mathbb{K}=\QQ(y_a)$ the field of rational functions in $y_a$, and the ideal $I$ is generated by the set of BAEs after the denominators have been cleared.
We leave all the details of the computation to section~\ref{subsec:N=2}, where this method will be applied to the computation of the topologically twisted index for ABJM at rank $N=2$.

%%%%%%%%%%%%%%%%%%%%%%%%%%%%%%%%%%%%%%%%%%%%%%%%%%%%%%%%%%%%%%%%%%%%%%%%%%%
\subsection{Example: $\mr{U}(N)_k$ with adjoint matter}
\label{subsec:example}

In order to become familiar with the prescription just presented, we test it in a simple example over which we have full control, before moving to the more complex ABJM case in the next subsection.
Consider the $\mathcal{N}=2$ $\mr{U}(N)_k$ Chern--Simons theory coupled to one adjoint chiral multiplet. The theory possesses a $\mr{U}(1)$ flavor symmetry and we denote by $y$ and $\fn$ the associated fugacity and background flux. The twisted partition function of this theory placed on $S^2 \times S^1$ was computed in section~3.2.5 of~\cite{Benini:2015noa}, and in the ``Bethe Ansatz'' formalism it takes the following expression%
\footnote{If the ordinary Jacobian $\mathbb{J} = \frac{\partial\ee^{\ii B_i}}{\partial x_j}$ is used instead, then $\det\mathbb{B} = \bigl(\prod_jx_j\bigr) \det\mathbb{J}$, which accounts for the extra $\prod_jx_j^{-1}$ present in~\cite{Benini:2015noa}. Moreover, for the sake of simplicity we set $\xi=1$ through a suitable rescaling of all the $x_i$.}
\begin{equation} \label{adj:TTI}
	Z = \frac{y^{\tilde{\fn} N^2/2}}{(1-y)^{\tilde{\fn} N}} \sum_\mathrm{BAE} \frac{1}{\det\mathbb{B}} \frac{\prod_{i \ne j} \Bigl(1 - \frac{x_i}{x_j}\Bigr)}{\prod_{i \ne j} \Bigl(1-y \frac{x_i}{x_j}\Bigr)^{\tilde{\fn}}} \,,  \qquad\qquad
	\mathbb{B} = \frac{\partial\ee^{\ii B_i}}{\partial\log x_j} \,,
\end{equation}
where $\tilde{\fn} = \fn-R+1$ is the shifted magnetic flux, $R$ is the R-charge of the adjoint field, and the sum runs over the unordered solutions to the Bethe Ansatz equations
\begin{equation}
	\ee^{\ii B_i} = x_i^k \prod_{j \ne i} \frac{x_i - y x_j}{x_j - y x_i} = 1 \,.
\end{equation}
Similarly to the ABJM case, both the index and the BAEs are invariant under permutations of the $x_i$, producing families of solutions with multiplicity equal to $N!$.

We set $N=2$ and $k=1$ throughout the remainder of this subsection, since in this case the BAEs can be easily solved analytically.

\paragraph{Direct computation}

In the case under consideration, the BAEs take the form
\begin{equation}
	x_1 \, \frac{x_1 - y x_2}{x_2 - y x_1} = 1 \,,  \qquad\qquad
	x_2 \, \frac{x_2 - y x_1}{x_1 - y x_2} = 1 \,,
\end{equation}
and their product immediately implies $x_1x_2=1$. Setting $x_1=x$ and $x_2=x^{-1}$ these equations simplify to
\begin{equation}
	(x-1) \bigl[x^2 + (1+y)x + 1\bigr] = 0 \,.
\end{equation}
There are in total three solutions to the BAEs,
\begin{equation}
	(x_1 = 1 , \; x_2 = 1) \,,  \qquad\quad  (x_1 = x_+ , \; x_2 = x_-) \,,  \qquad\quad  (x_1 = x_- , \; x_2 = x_+) \,,
\end{equation}
where we defined
\begin{equation}
	x_\pm = \frac{-1-y \pm \sqrt{y^2+2y-3}}{2} \,,  \qquad\qquad  x_+ x_- = 1 \,.
\end{equation}
However, the first solution does not contribute to the index due to the Vandermonde determinant ${\prod_{i \ne j} (x_i-x_j)}$, whereas the second and third ones, being equivalent, must be considered as if they were one.
Substituting this solution into~\eqref{adj:TTI} yields the exact expression
\begin{equation}
	Z = \frac{y^{2\tilde{\fn}}(1-y^2)^{1-2\tilde{\fn}}}{(1-y)^{\tilde{\fn}}} \,.
\end{equation}

\paragraph{Algebraic geometry approach}

After clearing the denominators, the BAEs become
\begin{equation}
	 f_1 \equiv x_1^2 - x_2 + y x_1 - y x_1 x_2 = 0 \,,  \qquad\quad   f_2 \equiv x_2^2 - x_1 + y x_2 - y x_1 x_2 = 0 \,.
\end{equation}
In order to exclude $(x_1=0,\;x_2=0)$, which is not a genuine solution to the original BAEs, we need to supplement these equations with the constraint
\begin{equation}
	f_3 \equiv x_1 x_2 - 1 = 0 \,.
\end{equation}
Choosing a \emph{degrevlex} (degree reverse lexicographic) ordering of the variables $(x_1,x_2)$, the ideal $I = \langle f_1,f_2,f_3 \rangle$ is generated also by the following Gr\"obner basis
\begin{equation}
	G = \{ x_2^2 - x_1 + y x_2 - y, \; x_1^2 + y x_1 - x_2 - y, \; x_1 x_2-1 \} \,.
\end{equation}
The quotient ring $V = \mathbb{K}[x_1,x_2]/I$, with field $\mathbb{K}=\QQ(y)$, admits the standard monomials $B = \{ x_2, x_1, 1 \}$, implying that $V$ is three-dimensional, in agreement with the three solutions to the BAEs previously constructed.

Moving to the second part of the computation, we begin rewriting the index in the schematic form
\begin{equation}
	Z = \frac{y^{2\tilde{\fn}}}{(1-y)^{2\tilde{\fn}}} \, \sum_{\mathrm{BAE}} \frac{P(x_i) \, \hat{P}(x_i)^{\tilde{\fn}}}{Q(x_i) \, \hat{Q}(x_i)^{\tilde{\fn}}} \,,
\end{equation}
where we defined
\begin{equation}
	\begin{aligned}
		P &= (x_1 - x_2)^2 (x_2 - y x_1) (x_1 - y x_2) \,, \qquad
		& \hat{P} &= x_1 x_2 \,, \\
		Q &= x_1^2 x_2^2 \bigl[ y x_1^2 + y x_2^2 + (y^2-3) x_1 x_2 \bigr] \,, \qquad
		& \hat{Q} &= (x_2 - y x_1) (x_1 - y x_2) \,.
	\end{aligned}
\end{equation}
The reason for separating the flux-dependent part will become clear shortly.
The companion matrices associated with these four polynomials can be constructed following the prescription presented above and, in the case of the polynomial $P$, we obtain
\begin{equation}
	M_P = (y^2-1)^2 \left(
	\begin{array}{ccc}
		-y-2 & 1    & 1 \\
		1    & -y-2 & 1 \\
		y+1  & y+1  & -2
	\end{array}
	\right) \,.
\end{equation}
After having obtained the four companion matrices $M_P$, $M_Q$, $M_{\hat{P}}$ and $M_{\hat{Q}}$, the index can be computed as
\begin{equation} \label{adj:trace}
	Z = \frac{y^{2\tilde{\fn}}}{2 (1-y)^{2\tilde{\fn}}} \, \tr\bigl( M_P \, M_Q^{-1} M_{\hat{P}}^{\tilde{\fn}} \, M_{\hat{Q}}^{-\tilde{\fn}} \bigr) \,.
\end{equation}
The additional factor of $2$ in the denominator is required to cancel the double counting of the two equivalent solutions obtained exchanging $x_1$ and $x_2$. We highlight that, with this prescription, the companion matrices need to be computed just once. Indeed, changing the value of the magnetic flux $\tilde{\fn}$ requires to perform again only the last step of the calculation, namely~\eqref{adj:trace}.
A sample piece of code to perform these computations using the software Singular~\cite{Singular441} is presented in appendix~\ref{app:singular-code}.

%%%%%%%%%%%%%%%%%%%%%%%%%%%%%%%%%%%%%%%%%%%%%%%%%%%%%%%%%%%%%%%%%%%%%%%%%%%
\subsection{ABJM theory}

In this subsection we return to the main subject of the present manuscript, the computation of the topologically twisted index for the ABJM theory at finite rank. As mentioned above, for computational simplicity, we restrict our analysis to the case of Chern--Simons level $k=1$, which will be assumed throughout the remainder of this paper.

Clearing the denominators in the Bethe Ansatz equations~\eqref{BAE=1}--\eqref{BAE=def} yields
\begin{equation}
	\begin{split}
	  f_i &= x_i \prod_{j=1}^N \left( x_i - y_3 \tilde x_j \right) \left( x_i - y_4 \tilde x_j \right) - \prod_{j=1}^N \left( x_i - y_1^{-1} \tilde x_j \right) \left( x_i - y_2^{-1} \tilde x_j \right) = 0 \,, \\
		\tilde{f}_j &= \tilde x_j \prod_{i=1}^N \left( x_i - y_3 \tilde x_j \right) \left( x_i - y_4 \tilde x_j \right) - \prod_{i=1}^N \left( x_i - y_1^{-1} \tilde x_j \right) \left( x_i - y_2^{-1} \tilde x_j \right) = 0 \,,
	\end{split}
\end{equation}
which constitute a system of $2N$ polynomial equations of degree $2N+1$ in the $2N$ variables $(x_i,\tilde{x}_j)$.
Let $I_0 = \langle f_i, \tilde{f}_j \rangle$ be the ideal generated by these polynomials for $i,j = 1,\ldots,N$. The set of solutions to $f_i = \tilde{f}_j = 0$ is usually larger than the genuine set of Bethe vacua, because clearing denominators can turn a point at which both numerator and denominator vanish into a spurious root.
A systematic way to remove such components is \emph{saturation}, which can be implemented constructing a polynomial $S_0$ that we want to be non-vanishing, in our case
\begin{equation} \label{sat-S0}
	S_0 = \prod_i x_i \tilde{x}_i \, \prod_{i,j} \left( x_i - y_1^{-1} \tilde x_j \right) \left( x_i - y_2^{-1} \tilde x_j \right) \,,
\end{equation}
introducing an auxiliary variable $s$ and defining the new ideal
\begin{equation}
 I = \langle I_0, \, s S_0-1 \rangle \cap \mathbb{K}[x_i,\tilde{x}_j] \,.
\end{equation}
The last condition ensures that $S_0 \neq 0$ for all the Bethe vacua, while the intersection reduces the extended ring $\mathbb{K}[x_i,\tilde{x}_j,s]$ to the initial one.

Moving to the construction of the ABJM topologically twisted index, we first separate the flux-dependent part of~\eqref{TTI:BAE} rewriting this relation as%
\footnote{We recall that, for $k=1$, it is always possible to set $\ft=\tilde{\ft}=0$.}
\begin{equation}
  Z = \prod_{a=1}^4 y_a^{-\frac{N^2 \fn_a}{2}} \sum_{\mathrm{BAE}} \Biggl[ \frac{P(x_i,\tilde{x}_j)}{Q(x_i,\tilde{x}_j)}  \, \prod_{a=1}^4 \hat{P}_a(x_i,\tilde{x}_j)^{\fn_a} \Biggr] \,,
\end{equation}
where we defined the polynomials $P$ and $Q$ such that
\begin{equation}
	\frac{P(x_i,\tilde{x}_j)}{Q(x_i,\tilde{x}_j)} = \frac{1}{\det \mathbb{B}} \, \frac{\prod_{i=1}^N x_i \tilde{x}_i \prod_{i \neq j} (x_j - x_i) (\tilde{x}_j - \tilde{x}_i)}{\prod_{a=1}^4 \hat{P}_a(x_i,\tilde{x}_j)}
\end{equation}
and the four polynomials $\hat{P}_a$ as
\begin{equation}
	\hat{P}_a(x_i,\tilde{x}_j) =
	\begin{cases}
		\prod_{i,j=1}^N (\tilde{x}_j - y_a x_i)  \qquad  a=1,2 \,, \\
		\prod_{i,j=1}^N (x_i - y_a \tilde{x}_j)  \qquad  a=3,4 \,.
	\end{cases}
\end{equation}
Once we have constructed the associated companion matrices $M_P$, $M_Q$ and $M_{\hat{P}_a}$, the topologically twisted index follows as
\begin{equation} \label{TTI:trace}
	Z = \frac{1}{(N!)^2} \prod_{a=1}^4 y_a^{-\frac{N^2 \fn_a}{2}} \tr\biggl( M_P \, M_Q^{-1} \prod_{a=1}^4 M_{\hat{P}_a}^{\fn_a} \biggr) \,,
\end{equation}
where the additional prefactor $1/(N!)^2$ cancels the overcounting of the solutions equivalent under exchanging $x_i$ or $\tilde{x}_j$.

%%%%%%%%%%%%%%%%%%%%%%%%%%%%%%%%%%%%%%%%%%%%%%%%%%%%%%%%%%%%%%%%%%%%%%%%%%%
\subsection{ABJM index at $N=2$}
\label{subsec:N=2}

Despite saturation being the most flexible and robust method for dealing with spurious roots, already at rank $N=2$ the computation is expensive. In this subsection, we present an alternative approach, applicable only to the case $N=2$, that proved to be computationally faster.

At $k=1$, equation~\eqref{equal-prod} permits to parametrize $(x_i,\tilde{x}_j)$ with the new variables $(u_i,\tilde{u}_j,z)$ such that
\begin{equation} \label{N2:para}
	x_i = z \, u_i \,,  \qquad\quad  \tilde{x}_j = z \, \tilde{u}_j \,,  \qquad\quad  \text{with}  \qquad\quad  \prod_{i=1}^2 u_i = \prod_{j=1}^2 \tilde{u}_j = 1 \,,
\end{equation}
which brings the Bethe Ansatz equations to the new form
\begin{equation}
	\begin{split}
	  f'_i &= z \, u_i \prod_{j=1}^2 \left( u_i - y_3 \tilde u_j \right) \left( u_i - y_4 \tilde u_j \right) - \prod_{j=1}^2 \left( u_i - y_1^{-1} \tilde u_j \right) \left( u_i - y_2^{-1} \tilde u_j \right) = 0 \,, \\
		\tilde{f}'_j &= z \, \tilde u_j \prod_{i=1}^2 \left( u_i - y_3 \tilde u_j \right) \left( u_i - y_4 \tilde u_j \right) - \prod_{i=1}^2 \left( u_i - y_1^{-1} \tilde u_j \right) \left( u_i - y_2^{-1} \tilde u_j \right) = 0 \,.
	\end{split}
\end{equation}
It is easy to show that there is no solution for $z=0$ and generic $y_a$, while the product constraints exclude zero $u_i$ and $\tilde{u}_j$, thus removing possible spurious roots, associated with the independent vanishing of the two products in $f'_i$ and $\tilde{f}'_j$. As a result, we can consistently use the ideal
\begin{equation}
	I = \bigl\langle f'_i, \tilde{f}'_j, u_1 u_2 - 1, \tilde{u}_1 \tilde{u}_2 - 1 \bigr\rangle \,.
\end{equation}
The computation of the topologically twisted index follows the same steps explained previously, with the parametrization~\eqref{N2:para} applied.
However, this prescription presents one caveat, due to the two-to-one nature of~\eqref{N2:para}. Indeed, this parametrization implies $z^2 = x_1 x_2$, therefore both $(u_i,\tilde{u}_j,z)$ and $(-u_i,-\tilde{u}_j,-z)$ are mapped to the same solution of the BAEs. To overcome this double counting, the trace~\eqref{TTI:trace}, when computed in the new variables, must be divided by an additional factor of $2$.

In principle, the prescription discussed so far can be applied to compute the ABJM topologically twisted index as a function of all the fugacities $y_a$ and for any given set of magnetic fluxes $\fn_a$, provided that the constraints~\eqref{eq:ABJMconstraints} are satisfied. However, when it comes to actual calculations, the system needs to be simplified by making a number of identifications.
Before doing so, we pause briefly to comment on the symmetries of the ABJM topologically twisted index. At $k=1$, invariance under permutations of the pairs $(\Delta_a,\fn_a)$ is expected as a consequence of the enhanced R-symmetry of ABJM theory. Indeed, as pointed out in~\cite{Benini:2015eyy} in the context of the large-$N$ expression, these parameters are associated with the four complex directions of the transverse $\CC^4$ geometry of the M2-branes. Since this symmetry is independent of the rank of the gauge group, we expect it to hold also at finite~$N$. Although it is not manifest in the Bethe Ansatz formulation, we have explicitly verified it numerically for $N=2,3$.
Taking this feature into account, we begin setting
\begin{equation} \label{identifications}
	\begin{aligned}
		& \fn_1 = \fn_2 = \fn_3 \equiv \fn \,,  \qquad\quad  && \fn_4 = 2 - 3\fn \,, \\
		& \Delta_1 = \Delta_2 = \Delta_3 \equiv \Delta \,,  \qquad\quad  && \Delta_4 = 2\pi - 3\Delta \,,  \qquad\quad  0 < \RE\Delta < \frac{2\pi}{3} \,,
	\end{aligned}
\end{equation}
which imply
\begin{equation}
	y_1 = y_2 = y_3 \equiv y = \ee^{\ii\Delta} \,,  \qquad\quad  y_4 = y^{-3} \,.
\end{equation}
Although the identification on the chemical potentials is not as well motivated as in section~4.1 of~\cite{Benini:2015eyy}, where the computation was performed in the large-$N$ limit, it remains a reasonable starting point for our analysis, given the symmetry properties of the index.

With the identifications~\eqref{identifications}, it was finally possible to perform all the computations required and to construct the index for several values of the magnetic flux. However, we present only a few representative cases, namely $\fn=0,\pm1$, as we will shortly derive an explicit expression for arbitrary $\fn$
\begin{align} \label{N2:index}
	& Z(y;1) = \frac{3 (1 + y^2)}{(1 - y)^4 (1 + y)^2} \, \frac{y^{10}}{(1 + y + y^2)^5 (1 - y + y^2)^3} \,, \nonumber \\
	& Z(y;0) = \frac{3 (1 + y^2)}{(1 - y)^4 (1 + y)^2} \, y (1 + y + y^2) \,, \\
	& Z(y;-1) = -\frac{3 (1 + y^2)}{(1 - y)^4 (1 + y)^2} \, \frac{3(1 + y + y^2)^4}{y^8} \, (1 + 3y^2 - 3y^4 - 11y^6 - 3y^8 + 3y^{10} + y^{12}) \nonumber \,.
\end{align}

By means of the algebraic geometry method discussed at the beginning of this section, for rank $N=2$ it is possible to solve explicitly the Bethe Ansatz equations and to obtain the expression of the topologically twisted index for generic magnetic flux~$\fn$.%
\footnote{This approach is valid in full generality, but due to computational restrictions, we apply it only to the case of three equal fluxes.}
Before delving into the details of the computation, we point out that a numerical study, carried out using the methods discussed in the next section, reveals that the BAEs at $N=2$ admit only two families of physical solutions.%
\footnote{The same result can be obtained employing the ideas of section~\ref{subsec:recurrence}.}
Consider now the two quantities
\begin{equation} \label{N2:rel1}
	\frac18 \sum_\mathrm{BAE} \delta^2 = \delta^2 \bigr|_A + \delta^2 \bigr|_B \,,  \qquad\quad
	\frac18 \sum_\mathrm{BAE} \delta^4 = \delta^4 \bigr|_A + \delta^4 \bigr|_B \,,
\end{equation}
where we defined $\delta = (u_1-u_2) (\tilde{u}_1-\tilde{u}_2)$.
The differences are inserted so as to receive contributions only from the two physical families of solutions, here dubbed $A$ and $B$, with $u_1 \neq u_2$ and $\tilde{u}_1 \neq \tilde{u}_2$, whereas the even powers are required to avoid cancellations due to summing over roots equivalent under the exchange of $u_i$ or $\tilde{u}_j$, which come with opposite sign. The factor of $1/8$ cancels the overcounting due to exchanges of $u_i$ or $\tilde{u}_j$ and the double-valuedness of the parametrization $(u_i,\tilde{u}_j,z)$. A vertical bar indicates that the quantity is evaluated at the given solution.
Using algebraic geometry we can compute~\eqref{N2:rel1} in terms of $y$ and use these two relations to obtain $\delta^2|_A$ and $\delta^2|_B$, independently. Similarly, we calculate $\delta^2 z^2|_{A,B}$, $\delta^2 (u_1+u_2)^2|_{A,B}$ and $\delta^2 (\tilde{u}_1+\tilde{u}_2)^2|_{A,B}$. Combining these results, and with the aid of numerical checks of the BAEs to correctly pair the ``$A$ quantities'' and the ``$B$ quantities'', we get $z^2$, $(u_1+u_2)^2$ and $(\tilde{u}_1+\tilde{u}_2)^2$ evaluated at the two solutions $A$ and $B$. With these ingredients, the two families of physical solutions to the Bethe Ansatz equations follow immediately and they read
\begin{equation}
	\begin{split}
		x_{1,2} &= -\frac{y \bigl(2 + (1 - \ii\sqrt3) \, y^2 \bigr)}{8 (1+y+y^2)^2 (1-y+y^2)} \Bigl[ (3+3y+y^2-y^3) - \ii\sqrt3 \, (1-y-y^2-y^3) \\
		& \pm (1+y) \sqrt{2(1-y) \bigl( (1+y) (3+2y+y^2) - \ii\sqrt3 \, (3+y+y^2-y^3) \bigr)} \Bigr] \,, \\
		\tilde{x}_{1,2} &= -\frac{2 + (1 - \ii\sqrt3) \, y^2}{8 (1+y+y^2)^2 (1-y+y^2)} \Bigl[ (1+2y+3y^2) - \ii\sqrt3 \, (1-y^2-2y^3) \\
		& \pm (1+y) \sqrt{-2(1-y) \bigl( (1-3y-4y^2-6y^3) + \ii\sqrt3 \, (1+y+2y^2) \bigr)} \Bigr] \,,
	\end{split}
\end{equation}
and
\begin{equation}
	\begin{split}
		x_{1,2} &= -\frac{y \bigl(2 + (1 + \ii\sqrt3) \, y^2 \bigr)}{8 (1+y+y^2)^2 (1-y+y^2)} \Bigl[ (3+3y+y^2-y^3) + \ii\sqrt3 \, (1-y-y^2-y^3) \\
		& \pm (1+y) \sqrt{2(1-y) \bigl( (1+y) (3+2y+y^2) + \ii\sqrt3 \, (3+y+y^2-y^3) \bigr)} \Bigr] \,, \\
		\tilde{x}_{1,2} &= -\frac{2 + (1 + \ii\sqrt3) \, y^2}{8 (1+y+y^2)^2 (1-y+y^2)} \Bigl[ (1+2y+3y^2) + \ii\sqrt3 \, (1-y^2-2y^3) \\
		& \pm (1+y) \sqrt{-2(1-y) \bigl( (1-3y-4y^2-6y^3) - \ii\sqrt3 \, (1+y+2y^2) \bigr)} \Bigr] \,,
	\end{split}
\end{equation}
where the overall signs can be fixed by substituting into the original BAEs.
Plugging these expressions in~\eqref{TTI:BAE} and summing over the two Bethe vacua, we obtain the remarkable result
\begin{equation}
	Z = (-1)^{\fn+1} \frac{\ii}{\sqrt3 (1-y)^4 (1+y)^2} \frac{y^{9\fn-1}}{(1+y+y^2)^{3\fn-1}} \Bigl[ \bigl( 1 + \ee^{\ii\pi/3} y^2 \bigr)^{3-6\fn} - \bigl( 1 + \ee^{-\ii\pi/3} y^2 \bigr)^{3-6\fn} \Bigr] \,.
\end{equation}
Expanding and combining the binomials inside the square brackets gives a sum of powers with coefficients proportional to $\ii\sin(k\pi/3)$, with $k\in\NN$, which are either $0$ or $\pm\ii\sqrt3/2$, thus canceling the imaginary unit and the irrational factor in the denominator. The result is therefore a rational function in $y$ with integer coefficients.

%%%%%%%%%%%%%%%%%%%%%%%%%%%%%%%%%%%%%%%%%%%%%%%%%%%%%%%%%%%%%%%%%%%%%%%%%%%
\subsection{Recurrence relation}
\label{subsec:recurrence}

Before considering higher values of the rank in the next section, we apply the techniques presented so far to construct a recurrence relation involving the topologically twisted index at fixed rank $N$ and for different fluxes $\fn$. This formula can be used to perform analytic consistency checks and to derive the expression of the index for larger values of $\fn$.

We begin by observing that the invariance of the BAEs under independent permutations of the $x_i$ and $\tilde{x}_j$ implies that the whole set of Bethe vacua can be organized in families of equivalent solutions. The redundancies associated with these families can be eliminated defining the new set of $2N$ variables
\begin{equation} \label{symm-var}
	s_k = \sum_{i_1<\ldots<i_k} x_{i_1} \ldots x_{i_k} \,,  \qquad\quad  \tilde{s}_k = \sum_{j_1<\ldots<j_k} \tilde{x}_{j_1} \ldots \tilde{x}_{j_k} \,,  \qquad\quad  k = 1,\ldots,N \,,
\end{equation}
and appropriately combining the Bethe Ansatz equations. This procedure produces an alternative set of equations in which the redundancies of equivalent solutions have been removed.
Construct the ideal associated with these polynomial equations and saturate it with respect to $S_0$ in~\eqref{sat-S0} and to the additional ideal $S_0' = \prod_{i<j} (x_i-x_j)^2 (\tilde{x}_i-\tilde{x}_j)^2$, so as to exclude the unphysical solutions for which $x_i=x_j$ or $\tilde{x}_i=\tilde{x}_j$, for some $i,j$.%
\footnote{Also the ideals $S_0$ and $S_0'$ need to be expressed in terms of the symmetrized variables~\eqref{symm-var}.}
This new ideal selects only the physical and inequivalent Bethe vacua, whose number, that we label $d$, is expected to correspond to the number of partitions of $N$, as we will see later.
Write the polynomials appearing in~\eqref{TTI:BAE} in symmetrized form by means of~\eqref{symm-var} and construct the associated companion matrices. Because the system of equations associated with the saturated ideal admits $d$ solutions, the quotient ring is $d$-dimensional and, thus, the companion matrices are $d \times d$ matrices.
Restricting to the identifications~\eqref{identifications} and suitably incorporating the prefactor into the matrices, in the same spirit of~\eqref{TTI:trace} the index can be written as%
\footnote{For clarity of notation, in the following formulas we suppress the explicit $y$-dependence and use the flux as a subscript.}
\begin{equation}
	Z_\fn = \tr\bigl( R T^\fn \bigr) \,.
\end{equation}
Given the characteristic polynomial of the matrix $T$
\begin{equation}
	\chi_T(\lambda) = \lambda^d + \zeta_{d-1} \lambda^{d-1} + \ldots + \zeta_0 \,,
\end{equation}
the Cayley--Hamilton theorem implies $\chi_T(T)=0$. Multiplying this equation by $R T^\fn$ and tracing the resulting matrix polynomial, we obtain the following recurrence relation valid for generic $\fn$:
\begin{equation} \label{recurrence}
 Z_{\fn+d} + \zeta_{d-1} Z_{\fn+d-1} + \ldots + \zeta_0 Z_\fn = 0 \,.
\end{equation}
Performing the whole computation provides the expression of the $\zeta_i$, however, even without explicit calculations, this construction ensures that such a relation exists. The coefficients can then be determined solving~\eqref{recurrence} if the topologically twisted index is known for a sufficiently large set of values of $\fn$.

With the knowledge of the coefficients $\zeta_i$ and the expression of $Z_\fn$ for some values of $\fn$, it is possible to use the recurrence relation~\eqref{recurrence} to obtain the ABJM topologically twisted index for any magnetic flux. A convenient way to do so is to formally define a \emph{generating function}, encoding the TTI for all values of $\fn$,%
\footnote{The construction is simpler if the cases of positive and negative magnetic fluxes are treated separately.}
\begin{equation}
	G_+(x) = \sum_{\fn=0}^{\infty} Z_\fn \, x^\fn \,,
\end{equation}
and to later derive the explicit form of this function.
Following the procedure described in~\cite{GF:1990}, we sketch the construction of $G_+$ in the case of $d=2$,
\begin{equation}
	Z_{\fn+2} + \zeta_1 Z_{\fn+1} + \zeta_0 Z_\fn = 0 \,.
\end{equation}
First, multiply each term in the recurrence relation by $x^{\fn+2}$ and sum over $\fn \in [0,+\infty)$
\begin{equation}
	\sum_{\fn=0}^{\infty} Z_{\fn+2} x^{\fn+2} + \zeta_1 \sum_{\fn=0}^{\infty} Z_{\fn+1} x^{\fn+2} + \zeta_0 \sum_{\fn=0}^{\infty} Z_\fn x^{\fn+2} = 0 \,.
\end{equation}
Rearranging the series and redefining the indices of summation, one arrives at the equation
\begin{equation}
	\bigl[ G_+(x) - Z_0 - Z_1 x \bigr] + \zeta_1 x \bigl[ G_+(x) - Z_0 \bigr] + \zeta_0 x^2 G_+(x) = 0 \,,
\end{equation}
which can be easily solved to obtain the generating function
\begin{equation}
	G_+(x) = \frac{Z_0 + (Z_1 + \zeta_1 Z_0) x}{1 + \zeta_1 x + \zeta_0 x^2} \,.
\end{equation}
The ABJM index with flux $\fn$ is extracted as the coefficient of the term $x^\fn$ in the generating function $G_+(x)$
\begin{equation}
	Z_\fn = [x^\fn] G_+(x) \,,  \qquad\qquad  \fn\geq0 \,.
\end{equation}
The formula for generic $d$ can be derived following the same steps,
\begin{equation}
	G_+(x) = \frac{\displaystyle\sum_{j=0}^{d-1} \Biggl( Z_j + \sum_{i=1}^j \zeta_{d-i} Z_{j-i} \Biggr) x^j}{1 + \displaystyle\sum_{j=1}^d \zeta_{d-j} x^j} \,,
\end{equation}
and allows to obtain the TTI for positive magnetic flux provided the ``initial conditions'' $(Z_0,Z_1,\ldots,Z_{d-1})$.

Applying the same strategy to the reversed recurrence relation, obtained substituting $\fn \mapsto -\fn-d$ in \eqref{recurrence} and dividing by $\zeta_0$, we derive an analogous formula for negative values of the flux
\begin{equation}
	G_-(x) = \sum_{\fn=0}^{\infty} Z_{-\fn} \, x^\fn =
	\frac{\displaystyle\sum_{j=0}^{d-1} \Biggl( \zeta_0 Z_{-j} + \sum_{i=1}^j \zeta_i Z_{i-j} \Biggr) x^j}{\displaystyle\sum_{j=0}^{d-1} \zeta_j x^j + x^d} \,,
\end{equation}
from which the ABJM topologically twisted index can be extracted as
\begin{equation}
	Z_{-\fn} = [x^\fn] G_-(x) \,,  \qquad\qquad  \fn\geq0 \,.
\end{equation}

%%%%%%%%%%%%%%%%%%%%%%%%%%%%%%%%%%%%%%%%%%%%%%%%%%%%%%%%%%%%%%%%%%%%%%%%%%%
%%%%%%%%%%%%%%%%%%%%%%%%%%%%%%%%%%%%%%%%%%%%%%%%%%%%%%%%%%%%%%%%%%%%%%%%%%%
\section{Homotopy continuation and polynomial reconstruction}
\label{sec:homotopy}

In our setup, computational limitations prevent the application of the prescription discussed in the previous section even at $N=3$. We therefore present a second method, which is based on a numerical approach and comprises primarily two parts. In the first, employing the \emph{homotopy continuation} method, the Bethe Ansatz equations are solved numerically for fixed values of the fugacities~$y_a$. The second step consists in reconstructing the analytical expression of the topologically twisted index starting from the set of data previously collected.

We open this section with a schematic review of the homotopy continuation method, drawing primarily on chapter~2 of~\cite{NSPSB:2013} (see also~\cite{NSSPAES:2005} for a more comprehensive exposition).
Consider the system of polynomial equations $F(z)=0$, with $F=(F_1,\ldots,F_n)$ and $z=(z_1,\ldots,z_n)$, whose solutions are the focus of this section. Consider an auxiliary system $G(z)=0$, with known isolated solutions $\hat{z}$ and that has at least the same number of solutions as $F(z)=0$. Construct a \emph{homotopy} $H(z,t)$ between these two systems, \ie\ a continuous deformation in the parameter $t$, with $t\in[0,1]$, such that $H(z,0)=F(z)$ and $H(z,1)=G(z)$. Let $z(t)$ be the solution path implicitly defined by $H(z(t),t)=0$, for $t\in[0,1]$, and $z(1)=\hat{z}$. Differentiating this condition with respect to the parameter $t$ we obtain the relation
\begin{equation}
	0 = \frac{\dd H_i(z,t)}{\dd t} = \sum_{j=1}^n \frac{\partial H_i(z,t)}{\partial z_j} \frac{\dd z_j(t)}{\dd t} + \frac{\partial H_i(z,t)}{\partial t} \,,
\end{equation}
which can be cast as a system of ordinary differential equations for the path $z(t)$
\begin{equation}
	\frac{\dd z(t)}{\dd t} = -\biggl( \frac{\partial H}{\partial z} \biggr)^{-1} \frac{\partial H}{\partial t} \,.
\end{equation}
Integrating these differential equations, it is possible to track the path $z(t)$ from each known solution $\hat{z}$ at $t=1$ to $t=0$, thus obtaining the complete set of solutions to the original system.
However, because in general the integration is performed numerically, it is not guaranteed that all the solutions are obtained, for instance due to insufficient numerical precision, path-tracking failure, paths escaping to infinity or other possible reasons. It is therefore of great importance to be able to verify in an independent way that all the solutions, or at least the ones that are needed, are returned by the numerical computation.

We close this brief review with a comment about the construction of the starting system $G(z)$. In case no solutions to the original system are known, there are different possible choices for the starting system, such as roots of unity, total degree, polyhedral or other systems that mirror the structure of $F(z)$. On the other hand, if the target system is specified by a set of parameters~$\alpha$ and for a given configuration~$\hat{\alpha}$ the solutions to $F(z;\alpha)$ are known, a common choice is to take $G(z)=F(z;\hat{\alpha})$ and to track this system to the desired values of the parameters~$\alpha$.

\vspace{\baselineskip}

With the homotopy continuation method at hand, it is possible to solve the BAEs for any given set of fugacities, and thus to obtain the associated numerical value of the topologically twisted index.
Due to computational difficulties, in the construction of the ABJM index we will make the same identifications of the fugacities as in~\eqref{identifications}, so as to reduce the problem to a single variable $y$. For this reason, the reconstruction method that we now expose considers only univariate functions.
Three additional pieces of information are also used. First, because both the Bethe Ansatz equations~\eqref{BAE=1}--\eqref{BAE=def} and the index in the Bethe Ansatz formulation~\eqref{TTI:BAE} can be converted into polynomials in~$y$, the Gr\"obner basis method implies that the sum over the Bethe vacua is a rational function in~$y$. Moreover, given the expression of the topologically twisted index for $N=2$ obtained in section~\ref{subsec:N=2}, it is natural to expect that the coefficients of these polynomials are integers for any rank~$N$, up to possible $\sqrt{y_a}$ inside the prefactor $\Xi$. Lastly, we recall that the ABJM topologically twisted index is invariant under inversion of the fugacities $y_a \mapsto 1/y_a$, which implies, in the present setup, that $Z(1/y) = Z(y)$.
Given these ingredients and the ability to calculate the index for arbitrary values of $y$, one possible approach is to interpolate the numerical results using a rational function%
\footnote{There are many algorithms in the literature to perform rational interpolation, such as Thiele's continued fraction method or Neville--Aitken-like algorithms (see, \eg, section~2.2 of~\cite{INA:1993}).}
and to manipulate the obtained expression to enforce the requirements of integer coefficients and invariance under $y \mapsto 1/y$. However, the standard interpolation methods appear to be highly sensitive to the input data and we were unable to obtain a correct expression. For this reason, we now discuss a different procedure that has proven successful.

Consider the following schematic expression for the index
\begin{equation}
	Z(y) = y^\mu \, \frac{\ma{P}(y)}{\ma{Q}(y)} \,,
\end{equation}
where $\mu\in\ZZ$ and $\ma{P}$, $\ma{Q}$ are polynomials. The term $y^\mu$ receives contributions both from the prefactor $\Xi$ in~\eqref{TTI:BAE-schem}, which under the identifications~\eqref{identifications} becomes $\Xi = y^{3N^2 (1 - 2\fn)}$, and from a possible $y^\nu$ inside $\ma{P}$ or $\ma{Q}$, which has been extracted for convenience.
For the index to be invariant under the inversion  $y \mapsto 1/y$, both the numerator and the denominator must transform into themselves, up to a common sign and a power of $y$. Schematically,
\begin{equation}
	\ma{P}(1/y) = \epsilon \, y^{-d_1} \ma{P}(y) \,,  \qquad\qquad  \ma{Q}(1/y) = \epsilon \, y^{-d_2} \ma{Q}(y) \,,
\end{equation}
where $\epsilon=\pm1$ and the integers $d_{1,2}$ need to satisfy the constraint $2\mu + d_1 - d_2 = 0$. It is easy to convince oneself that $d_1$ and $d_2$ must be the degree of $\ma{P}$ and $\ma{Q}$, respectively.
Let us focus, for the moment, on the numerator. When $\epsilon=-1$, at $y=1$ we have $\ma{P}(1) = -\ma{P}(1)$, hence $\ma{P}(1) = 0$, and we can therefore extract $(1-y)$, responsible for the change of sign under inversion, and make $\epsilon=+1$.
If $\epsilon=+1$ and $d_1$ is odd, at $y=-1$ we have $\ma{P}(-1) = -\ma{P}(-1)$, hence $\ma{P}(-1) = 0$, implying that we can factor out $(1+y)$ and make $d_1$ even. The same argument applies to $\ma{Q}$. As a result, without loss of generality, we can consider $\epsilon=+1$ and even $d_{1,2}$, in which case the polynomials are \emph{palindromic} and, in the case of $\ma{P}$, it takes the form
\begin{equation} \label{palindromic}
	\ma{P}(y) = p_0 + p_1 y + p_2 y^2 + \ldots + p_1 y^{2m-1} + p_0 y^{2m} \,,
\end{equation}
with $d_1=2m$. The numerator is completely characterized by the set of $m+1$ integers $p_j$, which need to be determined.

From now on, we assume that the structure of the denominator $\ma{Q}$ and the value of $\mu$ are known. This is the most delicate and heuristic part of the prescription, which will be discussed in more detail later, when the index for rank $N=3,4,5$ will be constructed.
In few words, guided by the low-rank formulas, we propose an ansatz for the denominator containing a certain set of poles and, through a numerical analysis, determine the order of these poles and obtain an estimate of $\mu$. Although this procedure does not rule out the existence of additional poles, the consistency of the results will support our assumption.
In this way, the problem of computing the index is reduced to determining the expression of a palindromic polynomial with integer coefficients, whose numerical values can be calculated for any desired fugacity $y$ from $\ma{P}(y) = y^{-\mu} \ma{Q}(y)\,Z(y)$.

A first approach would be to evaluate $\ma{P}$ at integer values of $y$, possibly prime numbers, round the results of the numeric computation to the nearest integer%
\footnote{Since solving the BAEs and computing the index involves finite-precision floating-point arithmetic, the resulting values cannot be exact integers. While the propagation of finite-precision errors is difficult to control during interpolation, this procedure allows us to reduce their impact by manually truncating the results, taking advantage of the fact that the exact values are known to be integers.}
and use these data to extract the coefficients. However, the need to handle high powers of large integer sample points makes this method not suitable for our system.
The procedure that we adopt consists in considering a different basis of independent elements (in place of the prime numbers), that can still produce integer quantities, but whose values remain manageable.
First, note that the polynomial $\hat{\ma{P}}(y) = y^{-m} \ma{P}(y)$ can be reorganized so as to depend on the quantities $u_{(j)} = y^j+y^{-j}$, with $j\in\NN$,
\begin{equation}
	\hat{\ma{P}}(y) = \sum_{j=0}^{m-1} p_j \bigl( y^{j-m} + y^{m-j} \bigr) + p_m \,.
\end{equation}
The coefficients $p_j$ are thus better conditioned on the unit circle, indeed, taking $y=\ee^{\ii a\pi/b}$, with $a,b\in\NN$ and $\gcd(a,b)=1$, we have $u_{(j)} = 2\cos\bigl(\frac{j a\pi}{b}\bigr)$.
On the one hand, the analytic expression~\eqref{palindromic} allows us to derive a set of linear combinations of $\hat{\ma{P}}(\ee^{\ii a\pi/b})$ expressed as linear combinations of the $p_j$ with integer coefficients, ensuring that these quantities are integers. Denoting them by $c_i$, we can invert the resulting relations to obtain analytic expressions for the $p_j$. On the other hand, we can evaluate the $c_i$ numerically, round the results to the nearest integers and substitute them into the expressions for the $p_j$, thereby reconstructing the full polynomial $\ma{P}(y)$.

In order to give a concrete idea of how this prescription works, we provide an example for a palindromic polynomial of degree $d_1=8$. A useful set of relations is
\begin{equation}
	\begin{aligned}
		c_1 &= \hat{\ma{P}}(\ee^{\ii\pi/2}) = 2p_0 - 2p_2 + p_4 \,, \\[0.6ex]
		c_2 &= \frac12 \bigl[ \hat{\ma{P}}(\ee^{\ii\pi/4}) + \hat{\ma{P}}(-\ee^{\ii\pi/4}) \bigr] = -2p_0 + p_4 \,, \\
		c_3 &= \frac{1}{2\sqrt2} \bigl[ \hat{\ma{P}}(\ee^{\ii\pi/4}) - \hat{\ma{P}}(-\ee^{\ii\pi/4}) \bigr] = -p_1 + p_3 \,, \\
		c_4 &= \frac12 \bigl[ \hat{\ma{P}}(\ee^{\ii\pi/6}) + \hat{\ma{P}}(-\ee^{\ii\pi/6}) \bigr] = -p_0 + p_2 + p_4 \,, \\
		c_5 &= \frac1{2\sqrt3} \bigl[ \hat{\ma{P}}(\ee^{\ii\pi/6}) - \hat{\ma{P}}(-\ee^{\ii\pi/6}) \bigr] = p_3 \,,
	\end{aligned}
\end{equation}
which can be inverted to obtain
\begin{equation}
	\begin{gathered}
	 	p_0 = \frac{c_1 - 3c_2 + 2c_4}{6} \,,  \qquad  p_1 = -c_3 + c_5 \,,  \qquad  p_2 = \frac{-c_1 - 3c_2 + 4c_4}{6} \,, \\
		p_3 = c_5 \,,  \qquad  p_4 = \frac{c_1 + 2c_4}{3} \,.
	\end{gathered}
\end{equation}
Additional relations can be constructed as consistency checks, such as
\begin{equation}
	c_\text{test} = \frac12 \bigl[ \hat{\ma{P}}(\ee^{\ii\pi/3}) - \hat{\ma{P}}(-\ee^{\ii\pi/3}) \bigr] = -2p_1 + p_3 = 2c_3 - c_5 \,.
\end{equation}

%%%%%%%%%%%%%%%%%%%%%%%%%%%%%%%%%%%%%%%%%%%%%%%%%%%%%%%%%%%%%%%%%%%%%%%%%%%
\subsection{ABJM index at $N=3,4,5$}

The machinery developed in this section can now be applied to construct the ABJM topologically twisted index for ranks $N\geq3$, starting from the case $N=3$.
We begin by noting that the denominator of the index at rank $N=2$ as in~\eqref{N2:index} includes polynomials coming from the factorization of $1-y^2$ and $1-y^6$. We then conjecture that these terms come from $1-y^N$ and $1-y^{3N}$, when restricting to $N=2$, with the latter arising from $y_4 = y^{-3}$.
Returning to $N=3$, our ansatz for the denominator $\ma{Q}$ will include both the terms already present for $N=2$ and additional terms arising from the factorization of $1-y^3$ and $1-y^9$, resulting in the proposed structure
\begin{equation} \label{N3:Q}
	\ma{Q} = (1-y)^{w_1} (1+y)^{w_2} (1+y+y^2)^{w_3} (1-y+y^2)^{w_4} (1+y^3+y^6)^{w_5} \,.
\end{equation}
To determine the order of every single pole and the value of $\mu$, we employ numerical techniques to study the behavior of the index close to these points and to $y=0$, so as to obtain an estimate on $w_i$ and $\mu$. To do so, we apply the homotopy continuation method explained at the beginning of this section and perform the computation using its implementation provided by the package HomotopyContinuation.jl~\cite{Breiding:2018} for the Julia programming language.
The results of this analysis are summarized in table~\ref{tab:N3:den}. Although their correctness cannot be guaranteed, the successful reconstruction of a reasonable expression for $\ma{P}$ will be a non-trivial outcome, providing strong evidence that our ansatz for $\ma{Q}$ includes all the poles of the index and that the extracted values for $\mu$ and $w_i$ are correct.
\begin{table}[ht]
	\centering
	\begin{tabular}{ c | c | C{3em} C{3em} C{3em} C{3em} C{3em} }
		\toprule
		$\fn$ & $\mu$ & $w_1$ & $w_2$ & $w_3$ & $w_4$ & $w_5$ \\
		\midrule
		$\ZZ_+$ & $17\fn-2$ & $6$ & $2$ & $18\fn-9$ & $6\fn-3$ & $9\fn-5$ \\
		$0$     & $2$       & $6$ & $2$ & $0$ & $0$ & $0$ \\
		$\ZZ_-$ & $17\fn-2$ & $6$ & $2$ & $0$ & $0$ & $0$ \\
		\bottomrule
	\end{tabular}
	\caption{Order of the poles of the ABJM topologically twisted index for $N=3$. The case $\fn=-1$ is exceptional, in that $\mu=-17$ instead of $-19$, but it still fits the general pattern with minor modifications.}
	\label{tab:N3:den}
\end{table}

Using the method explained above, we were able to reconstruct the numerator $\ma{P}$, hence the full topologically twisted index $Z$, for values of the magnetic flux ranging from $\fn=-5$ to $\fn=5$. These expressions were later numerically double-checked with a large set of randomly sampled complex values of $y$. Here, we report the ABJM index for $\fn=0,\pm1$, while the remaining cases are provided in the supplementary material:
\begin{equation}
	\begin{split}
		Z(y;0) &= -\frac{y^2}{\ma{Q}(y)} \, (3 + 13y + 19y^2 + 29y^3 + 34y^4 + 29y^5 + 19y^6 + 13y^7 + 3y^8) \,, \\
		Z(y;1) &= y^{15} \, \frac{\ma{P}_{(1)}(y)}{\ma{Q}(y)} \,,  \qquad\qquad\qquad  Z(y;-1) = y^{-17} \, \frac{\ma{P}_{(-1)}(y)}{\ma{Q}(y)} \,,
	\end{split}
\end{equation}
where the numerators $\ma{P}_{(1)}$ and $\ma{P}_{(-1)}$ are palindromic polynomials expanded as in~\eqref{palindromic}, whose coefficients are collected in table~\ref{tab:coeff_P}, whereas the denominators $\ma{Q}$ have the structure~\eqref{N3:Q}, with the appropriate values of $w_i$ given in table~\ref{tab:N3:den}.
The consistency of these results was also verified by means of the recurrence relation derived in section~\ref{subsec:recurrence}. Selecting a subset of values of $\fn$, one can determine the coefficients $\zeta_i$ appearing in~\eqref{recurrence} and use them to test the ABJM index for the remaining magnetic fluxes. Additionally, the topologically twisted index for values of $\fn$ outside the interval $[-5,5]$ can be obtained applying, again, the recurrence relation~\eqref{recurrence}.
\begin{table}[ht]
  \centering
  \begin{tabular}[t]{ cr @{\quad} | @{\quad} cr }
  	\toprule
    $j$ & $p_j$ & $j$ & $p_j$ \\
    \midrule
    $0$ & $1$  & $7$  & $40$  \\
    $1$ & $2$  & $8$  & $65$  \\
    $2$ & $4$  & $9$  & $88$  \\
    $3$ & $6$  & $10$ & $107$ \\
    $4$ & $6$  & $11$ & $136$ \\
    $5$ & $12$ & $12$ & $157$ \\
    $6$ & $26$ & $13$ & $158$ \\
    \bottomrule
  \end{tabular}
  \qquad\qquad
	\begin{tabular}[t]{ cr @{\quad} | @{\quad} cr @{\quad} | @{\quad} cr }
		\toprule
		$j$ & $p_j$ & $j$ & $p_j$ & $j$ & $p_j$ \\
		\midrule
		$0$ & $9$     & $8$  & $-29810$  & $16$ & $976573$   \\
		$1$ & $60$    & $9$  & $-69420$  & $17$ & $1250264$  \\
		$2$ & $217$   & $10$ & $-124782$ & $18$ & $1167829$  \\
		$3$ & $586$   & $11$ & $-176344$ & $19$ & $608972$   \\
		$4$ & $1223$  & $12$ & $-181258$ & $20$ & $-367374$  \\
		$5$ & $1528$  & $13$ & $-81284$  & $21$ & $-1499708$ \\
		$6$ & $-394$  & $14$ & $167622$  & $22$ & $-2407057$ \\
		$7$ & $-8678$ & $15$ & $553718$  & $23$ & $-2753630$ \\
		\bottomrule
	\end{tabular}
	\caption{Coefficients $p_j$ of the polynomials $\ma{P}_{(1)}$ (left) and $\ma{P}_{(-1)}$ (right) when expanded as in~\eqref{palindromic}, with $m=13$ and $m=23$, respectively.}
	\label{tab:coeff_P}
\end{table}

The derivation of the exact expression of the index rests on the recovery of the whole set of physical Bethe vacua. For $N=3$, the homotopy continuation method always returned the same number of solutions for any value of $y$ that we used, strongly hinting at the fact that all the solutions are retrieved. In particular, the number of inequivalent physical solutions is $d=3$. The reliability of this result is supported by the accuracy of the form of the ABJM index that we obtained.

The ABJM topologically twisted index at higher ranks can be constructed following the same prescription as for the $N=3$ case, provided that all the physical roots of the Bethe Ansatz equations are found. To this end, it can be useful to employ the set of symmetrized variables~\eqref{symm-var}, which allow to construct an alternative system of equations with a lower total degree and, eliminating the redundancies associated with equivalent Bethe vacua, to reduce the number of distinct solutions. With the computational resources at our disposal and employing the package HomotopyContinuation.jl, we were able to obtain results for $N=4$ and $N=5$. In contrast to the $N=3$ case, for both $N=4$ and $N=5$, different values of $y$ returned different total numbers of solutions  (including non-physical and equivalent ones). However, the number of inequivalent physical Bethe vacua was constant, in particular $d=5$ for $N=4$ and $d=7$ for $N=5$. This fact alone does not guarantee the correctness of these values, but the consistency of the expressions of the ABJM indices that we derived strongly supports them.
After finding the physical roots, one can move to the polynomial construction of the index. The study of both $N=4$ and $N=5$ cases confirms that a correct ansatz for the denominator needs to include both the terms appearing in $\ma{Q}$ for lower ranks and terms resulting from the factorization of $1-y^N$ and $1-y^{3N}$. A numerical analysis determines the form of $\ma{Q}$ and the reconstruction of $\ma{P}$ follows the path already traced.
Using this method, we constructed the ABJM topologically twisted index for rank $N=4$ and magnetic fluxes $\fn\in[-5,5]$ and for $N=5$ and $\fn\in[-5,3]$. All the results are collected in the supplementary material.
Similarly to the $N=3$ case, the ABJM index for $N=4$ can be tested and extended to $\fn\notin[-5,5]$ using the recurrence relation~\eqref{recurrence}, whereas for $N=5$ the index is known for too few values of $\fn$ to apply this strategy.

\section{Holographic analysis}\label{sec:comparison}

In this section we compare the results that we have obtained for the TTI of ABJM with physical observables from the dual supergravity theory. The ABJM theory describes the low-energy dynamics of $N$ M2-branes on $\mathbb{C}^4/\mathbb{Z}_k$. At large $N$ it is thus dual to M-theory on $\AdS_4 \times S^7/\mathbb{Z}_k$, when $N \gg k$. Moreover, the theory also admits a 't Hooft limit, for $N \gg 1$ but with fixed ratio $N/k$, which is dual to type IIA string theory on $\AdS_4 \times \mathbb{CP}^3$.

In the large-$N$ limit, with $N \gg k$, the TTI of ABJM allows to reproduce the entropy of a class of asymptotically $\AdS_4$ static black holes preserving two real supercharges \cite{Benini:2015eyy}. These black holes are purely magnetically charged and arise as solutions to the maximal $D=4$, $\ma N=8$ gauged supergravity, therefore, once embedded in eleven-dimensional supergravity, they give rise to asymptotically $\AdS_4 \times S^7$ black hole backgrounds. Furthermore, it was shown in~\cite{Benini:2016rke} that the entropy of a class of $\AdS_4$ dyonic black holes can be recovered from the topologically twisted index of a twisted and mass-deformed ABJM theory. We will be mainly interested in the latter black holes, as the presence of electric charges allows to perform a comparison with an expansion of the index in the spirit of the analysis performed in \cite{Murthy:2020scj, Agarwal:2020zwm, Deddo:2025jrg} for the small-rank superconformal index of $\ma{N}=4$ Super Yang--Mills.
Schematically, the idea is to compare the logarithm of the degeneracies of states counted by the index at a given set of charges with the entropy of the dual black hole at the same charges. While we know that these quantities match in the large-$N$ limit, \textit{a priori} we do not expect an agreement at small $N$, where  quantum effects should become more relevant, as the entropy is computed in the classical supergravity regime. Nevertheless, the states counted by the unrefined superconformal index of $\ma{N}=4$ SYM exhibit a remarkable proximity with the entropy of the dual black hole even at small ranks \cite{Murthy:2020scj, Agarwal:2020zwm, Deddo:2025jrg}, for large enough charges, and this motivates our analysis.

Before reviewing $\AdS_4$ dyonic black holes and the derivation of their entropy from supergravity, we begin this section with a comparison between our small-rank results and the expression obtained at large $N$.

\subsection{Comparison with the large-$N$ expression}\label{subsec:largeN}

\begin{figure}[ht]
  \centering
  \subfloat[][$\mathfrak{n}=3$]
  {\includegraphics[width=.48\textwidth]{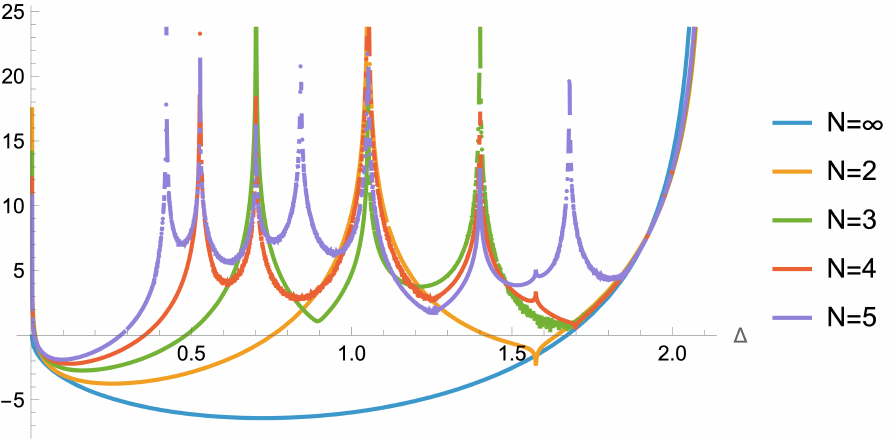}} \quad
  \subfloat[][$\mathfrak{n}=-3$]
  {\includegraphics[width=.48\textwidth]{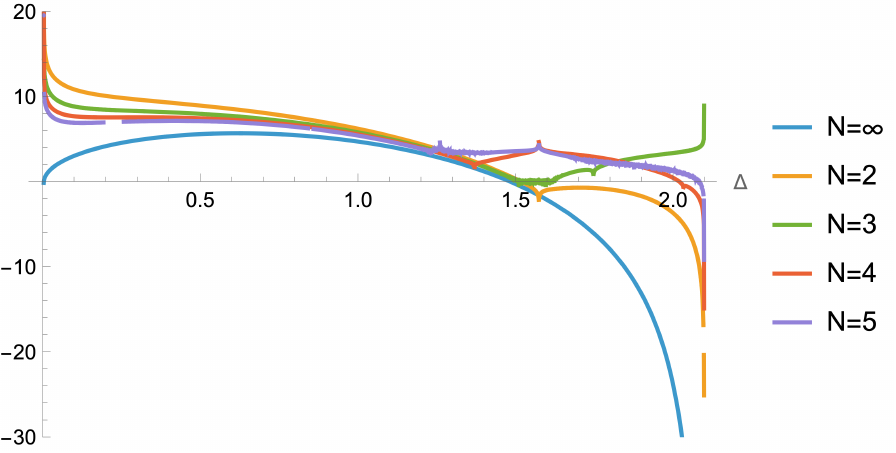}}
  \caption{Plots of $N^{-3/2}\RE \log Z_N$, at fixed magnetic flux, for different values of the rank $N$. The blue curve represents the result from the large-$N$ computation, while the others are the results for finite $N$. In all the curves the prefactor $N^{-3/2}$ has been inserted to remove the dependence on $N$.}
  \label{fig:RL}
\end{figure}

We start by comparing the behavior of our results with the expectation from large $N$. To do so, we restrict to real chemical potentials $\Delta_a$, which lead to magnetic black holes in the bulk. We choose as a reference the formula that leads to the Bekenstein--Hawking entropy, but prior to extremization, given by \eqref{ReLogZ}. For our particular choice of identification of fluxes and fugacities \eqref{identifications}, this quantity reduces to
\begin{equation}
  \mr{Re} \log Z (\Delta) = - \frac{2N^{3/2}}{3} \sqrt{ \frac{2\Delta}{2\pi-3\Delta}} \left( 3 \pi \fn + (1-6\fn) \Delta \right) \, .
\end{equation}
Dividing it by $N^{3/2}$, we can factor out the expected large-$N$ dependence from the rank of the gauge group, and we can compare it with the analogous quantities obtained from our $Z_N$ at small ranks, after writing them as functions of the chemical potentials $\Delta$. In figure \ref{fig:RL}(a) we plot the comparison for $\fn = 3$, while in figure \ref{fig:RL}(b) for $\fn=-3$.
If we look at the plots with positive magnetic fluxes we can see that they show a behavior similar to the large-$N$ function (in blue) at the right endpoint of the interval. Nevertheless, the finite-$N$ general behavior is strongly affected by divergences coming from zeros and poles of the index. This is even more evident in the plots with negative magnetic fluxes, for which the presence of a pole at the origin spoils the behavior of the functions evaluated at small ranks.
We do not have a definite interpretation of these results. From an analytical point of view, one might initially expect that the poles and zeros that appear at small ranks might be subleading in $N$, making them negligible in the large-$N$ limit. From our data it seems that this is not the case, but it could also be a very special case due to our identification of chemical potentials.
Another possible explanation for this behavior could lie in the approximation used to compute the large-$N$ expression, in which only the dominant Bethe root is considered. The finite-$N$ divergences could thus come from the other roots that are included in the exact finite-rank computation.
On the other hand, from a physical point of view, the poles may signal the presence of infinite towers of supersymmetric states whose contributions do not cancel among each other. Such towers  could be associated with non-compact flat directions in the potential, which are not distinguished by different flavors.
 In any case, a more refined study of the TTI would be needed, to understand which features come from the identification of fugacities that we are considering and which ones carry physical information.

\subsection{AdS$_4$ dyonic black holes}

We can now move to the comparison with the Bekenstein--Hawking entropy of the dyonic black holes dual to the mass-deformed ABJM theory.
These black holes are solutions of eleven-dimensional supergravity with $\AdS_4 \times S^7$ vacuum. This theory can be consistently reduced to (maximal) $D=4$, $\mathcal{N}=8$ gauged supergravity, which can be further truncated to the so-called magnetic STU model of $D=4$, $\mathcal{N}=2$ gauged supergravity, characterized by three vector multiplets, the prepotential
\begin{equation}
	\mathcal{F}(X) = -2\ii \sqrt{X^0 X^1 X^2 X^3}
\end{equation}
and purely electric gauging (see section 3 of~\cite{Benini:2015eyy} for a more detailed discussion).
The general theory is parameterized by eight gauge couplings, arranged in a symplectic vector
\begin{equation}
	\cG = (g^\Lambda, g_\Lambda) \,,  \qquad\qquad  \Lambda = 0, \ldots, 3\,,
\end{equation}
and the gauging that we consider consists in setting $g^\Lambda=0$, $g_\Lambda = g$, with $L_{\AdS_4}^2 = 1/2g^2$.
The most general black hole solution with event horizon described by a Riemann surface with genus~$\mathrm{g}$ is identified by its four magnetic and four electric charges, arranged in the symplectic vector
\begin{equation}
	\cQ = (p^\Lambda, q_\Lambda) \,.
\end{equation}
In a frame with purely electric gauging $g_\Lambda$, quantization of the fluxes imposes the following Dirac quantization conditions (no summation over~$\Lambda$)
\begin{equation}
	\mathrm{Vol}(\Riemann) \, p^\Lambda g_\Lambda \in 2\pi\ZZ \,,  \qquad  \frac{\mathrm{Vol}(\Riemann) \, q_\Lambda}{4G_\mathrm{N} g_\Lambda} \in 2\pi\ZZ \,,
\end{equation}
where $G_\mathrm{N}$ is the four-dimensional Newton's constant.
In addition, the charges are constrained by supersymmetry to satisfy
\begin{equation} \label{susy}
	\langle \cG, \cQ \rangle = g_\Lambda p^\Lambda - g^\Lambda q_\Lambda = -\kappa \,,
\end{equation}
with $\kappa=1$ for $\mathrm{g}=0$ (spherical horizon), $\kappa=0$ for $\mathrm{g}=1$ (toroidal horizon) and $\kappa=-1$ for $\mathrm{g}>1$ (hyperbolic horizon).

The entropy of the black hole can be written in the following compact form~\cite{Halmagyi:2013qoa,Katmadas:2014faa}
\begin{equation} \label{entropy}
	S_{BH}(p^\Lambda,q_\Lambda) = \frac{\mathrm{Vol}(\Riemann)}{4G_\mathrm{N}} \sqrt{\frac{I_4(\cG,\cG,\cQ,\cQ) \pm \sqrt{I_4(\cG,\cG,\cQ,\cQ)^2 - 64 I_4(\cG) \, I_4(\cQ)}}{8I_4(\cG)}} \,,
\end{equation}
where $I_4$ is the quartic invariant, whose definition can be found, \eg, in~\cite{Halmagyi:2014qza}.%
\footnote{In order to apply this formalism, we first need to rotate the symplectic section $\mathcal{V} = (X^\Lambda, \partial_\Lambda \mathcal{F})$ in such a way to bring our prepotential to the cubic form $\mathcal{F} = -\frac{X^1 X^2 X^3}{X^0}$.}
In the electric gauging, $I_4(\cG) = 4g^4 = L_{\AdS_4}^{-4}$.
Importantly, the charges must satisfy this additional constraint~\cite{Halmagyi:2013qoa,Halmagyi:2014qza}
\begin{equation} \label{grav:constr}
	\begin{split}
		& 4I_4(\cG) \, I_4(\cG,\cQ,\cQ,\cQ)^2 + 4I_{4}(\cQ) \, I_{4}(\cQ,\cG,\cG,\cG)^2 \\
		& \qquad\qquad - I_4(\cG,\cQ,\cQ,\cQ) \, I_4(\cG,\cG,\cQ,\cQ) \, I_4(\cQ,\cG,\cG,\cG) = 0 \,.
	\end{split}
\end{equation}
Constraints~\eqref{susy} and~\eqref{grav:constr} reduce the number of free parameters from eight to six.
Additional restrictions on the charges come from requiring that the black hole solution is well-defined and regular. First, we need the entropy~\eqref{entropy} to be real, which, among other conditions, imposes to choose the positive sign in the above formula. Moreover, the following quantity, related to the signature of the spacetime metric, needs to be positive~\cite{Halmagyi:2014qza}
\begin{equation} \label{grav:positive}
	v_2 = -\frac{I_4(\cG,\cG,\cG,\cQ)^3 I_4(\cG,\cQ,\cQ,\cQ)^3 + 36 \bigl[ I_4(\cQ) \, I_4(\cG,\cG,\cG,\cQ)^2- I_4(\cG) \, I_4(\cG,\cQ,\cQ,\cQ)^2 \bigr]^2}{9 I_4(\cG,\cG,\cG,\cQ)^2 I_4(\cG,\cQ,\cQ,\cQ)^2 \bigl[ \kappa I_4(\cG,\cG,\cQ,\cQ) + 2 \langle I'_4(\cG), I'_4(\cQ) \rangle \bigr]} \,.
\end{equation}

Notice that the entropy~\eqref{entropy} can also be obtained by means of the attractor mechanism, which, ultimately, states that the entropy of a black hole with charges $(p^\Lambda, q_\Lambda)$ can be obtained extremizing the entropy function
\begin{equation}
  \label{I_sugra}
	\mathcal{I}_\mathrm{sugra}(Y) = \ii \, \frac{\mathrm{Vol}(\Riemann)}{4G_\mathrm{N}} \bigl[ p^\Lambda \partial_\Lambda \mathcal{F}(Y) - q_\Lambda Y^\Lambda \bigr]
\end{equation}
with respect to~$Y^\Lambda$, with $\sum_\Lambda g_\Lambda Y^\Lambda = 1$ in the case of electric gauging, and subject to the supersymmetry constraint~\eqref{susy} and the requirement of $\mathcal{I}_\mathrm{sugra}$ at the extremum to be real and positive. The latter condition fixes one of the four electric charges in terms of the remaining electromagnetic ones, thus reducing the number of free parameters, in analogy with~\eqref{grav:constr}. Regularity of the black hole might impose additional restrictions on the allowed values of the charges, equivalent to the one in equation~\eqref{grav:positive}.

\paragraph{Holographic dictionary}

The field theory construction can be recovered by means of the following identifications among the fluxes ($a=4 \; \leftrightarrow \; \Lambda=0$)
\begin{equation} \label{nqtopq}
	2\pi\fn_a \; \leftrightarrow \; -\mathrm{Vol}(\Riemann) \, g p^\Lambda \,,  \qquad  2\pi\fq_a \; \leftrightarrow \; \frac{\mathrm{Vol}(\Riemann) \, q_\Lambda}{4G_\mathrm{N} g} \,,
\end{equation}
and using the AdS/CFT dictionary
\begin{equation}
  \label{GtoN}
	\frac{1}{2g^2 G_\mathrm{N}} = \frac{2\sqrt2}{3} \, N^{3/2} \,.
\end{equation}
Indeed, in the large-$N$ limit, the logarithm of the degeneracy of the BPS states in the dual CFT is obtained by extremizing~\cite{Benini:2016rke}
\begin{equation}
	\mathcal{I}_\mathrm{CFT}(\Delta) = -\sum_{a=1}^4 \biggl( \frac{N^{3/2}}{3}\sqrt{2\Delta_1 \Delta_2 \Delta_3 \Delta_4} \, \frac{\fn_a}{\Delta_a} + \ii \fq_a \Delta_a \biggr) \,,
\end{equation}
with the constraint $\sum_a \Delta_a = 2\pi$. This quantity coincides with \eqref{I_sugra} upon using \eqref{nqtopq}--\eqref{GtoN} and the identification
\begin{equation}
	\Delta_a \; \leftrightarrow \; 2\pi g Y^\Lambda \,.
\end{equation}

Thus, using \eqref{GtoN}, we can write the entropy \eqref{entropy} as a function of the rank $N$ of the gauge group of the dual field theory, instead of the Newton's constant. This allows us to make a comparison between the ``entropy'' and the ``states'' counted by the TTI at small $N$, as we clarify in the next section.

\subsection{Comparison of TTI and entropy}

We can now compare the entropy of $\AdS_4$ dyonic black holes computed from supergravity with the degeneracies of states counted by the TTI of the dual twisted and mass-deformed ABJM theory. The latter can be read from the topologically twisted index of ABJM, by considering complexified chemical potentials $\Delta_a = \tilde\Delta_a + \ii\beta\sigma_a$, where $\tilde\Delta_a$ can be identified with flavor flat connections and $\sigma_a$ with real masses \cite{Benini:2016rke}.\footnote{We recall that in \cite{Benini:2015eyy}, where the entropy of $\AdS_4$ magnetic black holes was reproduced from the TTI of ABJM, the chemical potentials $\Delta_a$ were considered to be real.} This index can be decomposed as a sum over sectors with fixed charges $\mathfrak{q}_a$ under $R_a/2$ as
\begin{equation}
  \label{Zu:2}
  Z(\Delta) = \sum_{\mathfrak{q}} \ee^{\ii \sum_{a=1}^3 \Delta_a (\mathfrak{q}_a - \mathfrak{q}_4)} Z_{\mathfrak{q}} \, .
\end{equation}
If we use the identification of the chemical potentials \eqref{identifications} and we make the substitution $\mathfrak{q}_1 + \mathfrak{q}_2 + \mathfrak{q}_3 \equiv 3\mathfrak{q}$, we can think of \eqref{Zu:2} as the Laurent expansion of the TTI at fixed rank $N$ and fixed flux $\mathfrak{n}$,
\begin{equation}
  \label{Zu:1}
  Z = \sum_{j = j_0}^{+\infty} Z_j y^j \, ,
\end{equation}
having identified $3(\mathfrak{q}-\mathfrak{q}_4) \equiv j$. From \eqref{Zu:1} we can read the degeneracies at each given ``charge'' $j$, represented by the integer coefficients $Z_j$.
Notice that, microcanonically, the identification of the chemical potentials does not directly imply an identification on the charges, and indeed states with unequal charges are still included in the counting.
Because the poles of the ABJM index at finite $N$, at least in the cases we considered, are all located at $|y|=1$, the Laurent series~\eqref{Zu:1} is convergent for $|y|<1$. In the opposite case, we can expand in $1/y$. Recalling that as the index is invariant under inversion of $y$, the resulting Laurent series will have an identical structure and the same coefficients as in~\eqref{Zu:1}, now associated with charges $j$ of opposite sign, but $j \in (-\infty,-j_0]$. This situation is the mirror counterpart of the previous one and describes configurations with opposite $j$.

Now, in analogy with the analysis made in \cite{Murthy:2020scj, Agarwal:2020zwm, Deddo:2025jrg}, we compare the logarithm of the absolute values of the degeneracies $\log | Z_j|$ with the value of the entropy $S_{\text{BH}}$ of the dual dyonic black hole, obtained from supergravity.\footnote{The supergravity regime is holographically dual to the large-$N$ limit in field theory. Nevertheless, using the holographic dictionary in \eqref{GtoN}, it is possible to map the Newton constant to the rank of the gauge group of the dual CFT, formally allowing us to compare the finite-$N$ index with the ``entropy'' of the dual black hole evaluated at the same $N$.} Before doing so, some comments are in order. The superconformal index of $\ma N=4$ Super Yang--Mills counts the supersymmetric states in the dual gravitational theory with given charges. At small charges, they are expected to correspond to gravitons, while at large charges they correspond to black hole microstates. In contrast, the matching of the states counted by the TTI and the gravitons/black hole microstates in the dual gravitational theory is not straightforward. Recall that the topologically twisted index can be interpreted as the Witten index of an effective one-dimensional quantum mechanics obtained by compactifying the three-dimensional theory on a sphere in the presence of magnetic fluxes. Thus, the TTI counts the protected supersymmetric ground states of such quantum mechanics, which describes the horizon of the dual black hole. The microscopic gravitational interpretation of these states is less understood. Nevertheless, as the entropy of $\AdS_4$ dyonic black holes can be retrieved from the TTI of ABJM in the large-$N$ limit, we believe that a finite-$N$ comparison can still be of some interest.

\begin{figure}[ht]
  \centering
  \subfloat[][$\mathfrak{n}=3$]
  {\includegraphics[width=.45\textwidth]{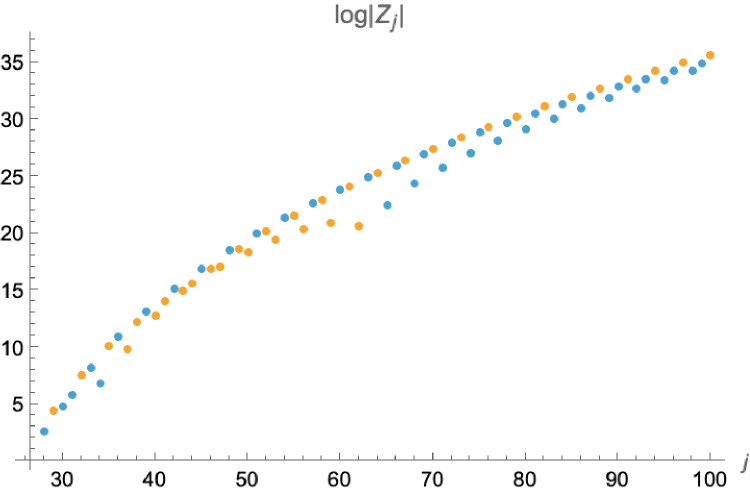}} \quad
  \subfloat[][$\mathfrak{n}=8$]
  {\includegraphics[width=.45\textwidth]{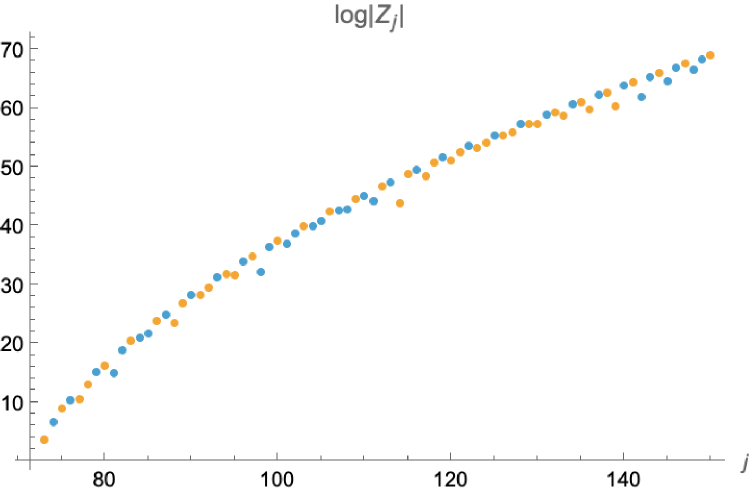}}
  \caption{Plots of the logarithm of the absolute value of the degeneracies $\log|Z_j|$ of the TTI, for rank $N=2$ and different positive magnetic fluxes $\mathfrak{n}$. Different colors are associated with different signs of the coefficients.}
  \label{fig:dN2}
\end{figure}

\begin{figure}[ht]
  \centering
  \subfloat[][Complete plot.]
  {\includegraphics[width=.45\textwidth]{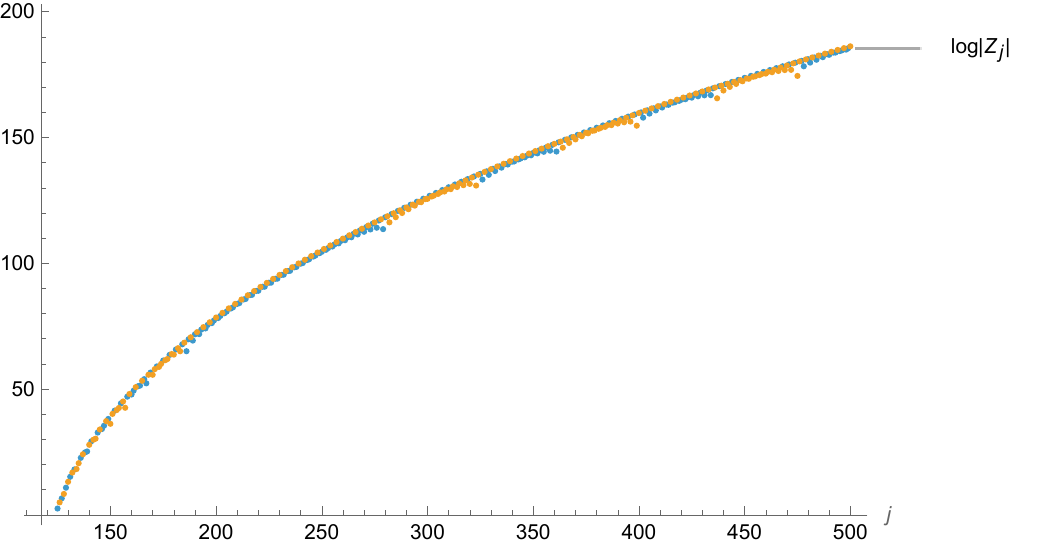}} \quad
   \subfloat[][Plot with $j\equiv0 \pmod{3}$.]
  {\includegraphics[width=.45\textwidth]{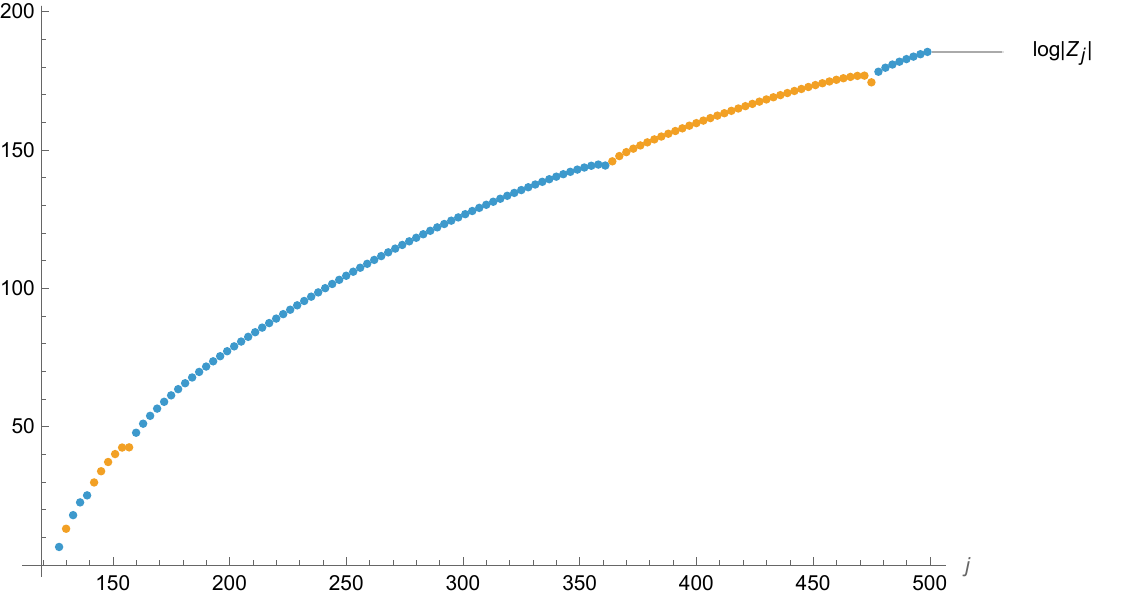}} \\
  \subfloat[][Plot with $j\equiv1 \pmod{3}$.]
  {\includegraphics[width=.45\textwidth]{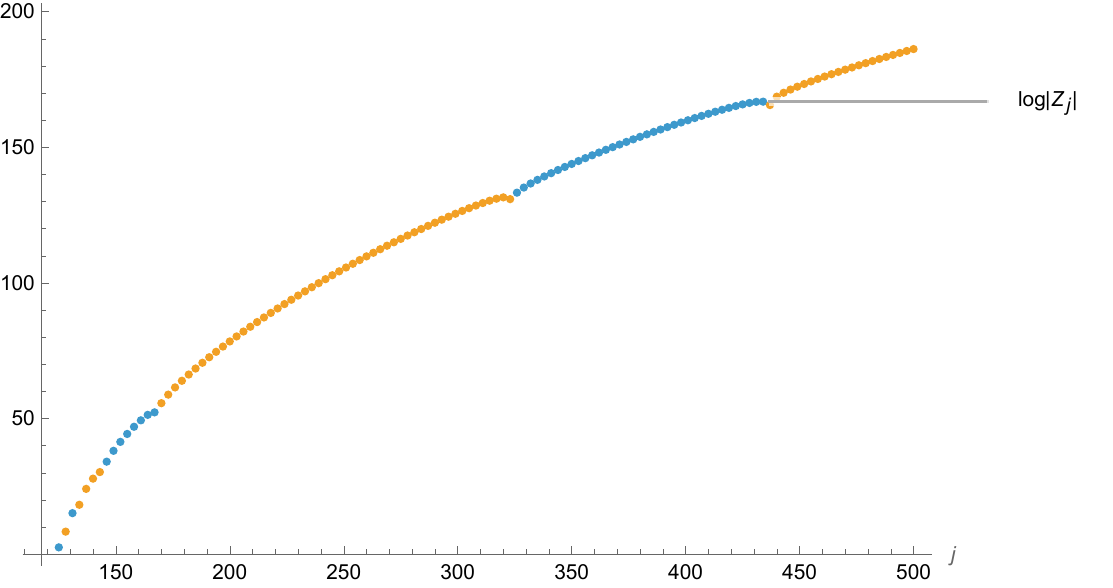}} \quad
  \subfloat[][Plot with $j\equiv2 \pmod{3}$.]
  {\includegraphics[width=.45\textwidth]{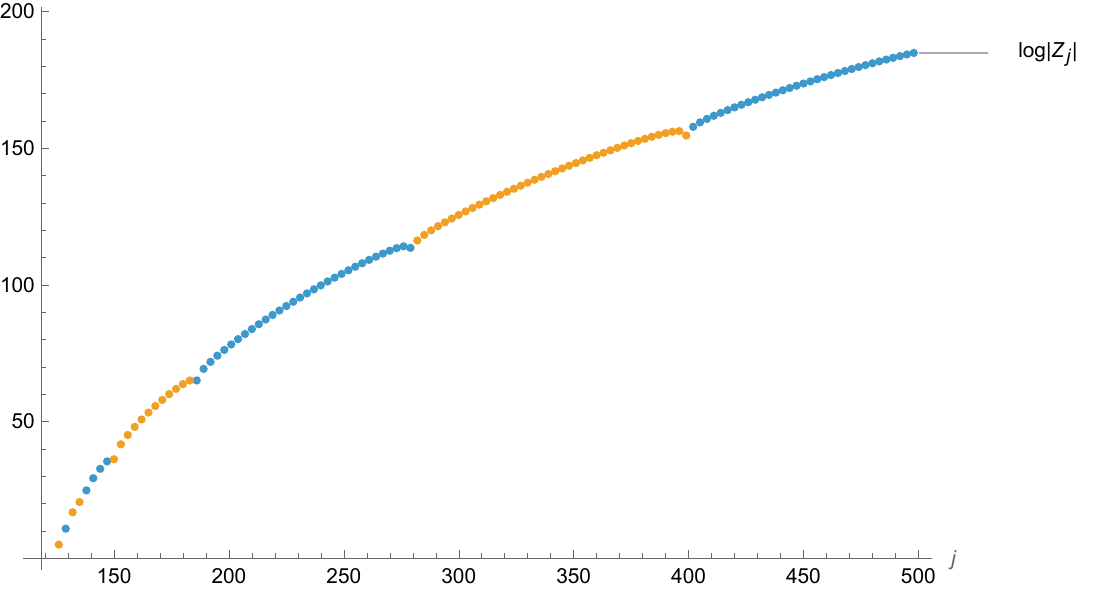}}

  \caption{Analysis of $\log|Z_j|$ for rank $N=4$ and magnetic flux $\mathfrak{n}=5$. Different colors are associated with different signs of the coefficients.}
  \label{fig:bumps}
\end{figure}

First, we present the plots of the distributions of the degeneracy of the TTI, which are given by discrete curves such as those shown in figure \ref{fig:dN2}, where we chose rank $N=2$ and magnetic fluxes $\fn=3$ and $\fn=8$.
The two different colors of the dots correspond to the different signs of the coefficients in the expansion. This behavior is quite similar to the one of the superconformal index of $\ma N=4$ SYM observed in \cite{Murthy:2020scj, Agarwal:2020zwm, Deddo:2025jrg}, as they show the same bumps (that will be more evident in figure \ref{fig:bumps}), due to the alternating signs in the index. The main difference is the starting point of the plots. While the superconformal index starts from the origin, due to the non-degeneracy of the ground state, the expansion of the TTI always starts from a certain positive charge $j_0$.

We can then compare these expansions of the TTI with the entropy of the dual dyonic black holes. To this end, we apply the identifications~\eqref{nqtopq} to trade the black hole charges $(p^\Lambda,q_\Lambda)$ for their holographic counterparts $(\fn_a,\fq_a)$.
Notice that the identification of chemical potentials that we are considering restricts the class of black holes against which we can compare.
The identification made on the chemical potentials, \ie\ $\Delta_1=\Delta_2=\Delta_3$, implies that grand canonical averages of the associated charges will be equal, thus selecting black holes with $\fq_1=\fq_2=\fq_3=\fq$.
A numerical study of the positivity of $v_2$ in~\eqref{grav:positive}, essential for having a well-defined black hole, reveals a qualitatively different behavior according to the sign of the magnetic flux $\fn$. In the case $\fn>0$, when~\eqref{grav:constr} is enforced $v_2$ is positive when the absolute value of the charge $j=3(\fq-\fq_4)$ exceeds a threshold $j_v$, whose expression depends non-trivially on $N$ and $\fn$. Conversely, for $\fn\leq0$ the black hole solution is well-defined only in a compact interval of charges $j$, namely $|j|<j_v$.
Because the present analysis will focus primarily on the comparison between $\log|Z_j|$ and $S_\mathrm{BH}$, we want to retain the whole infinite Laurent series~\eqref{Zu:1}, also for large values of $j$. As a consequence, we will consider black holes with positive magnetic charge $\fn$, which present no upper bound on $j$.

\begin{figure}[ht]
  \centering
  \subfloat[][$\mathfrak{n}=1$]
  {\includegraphics[width=.45\textwidth]{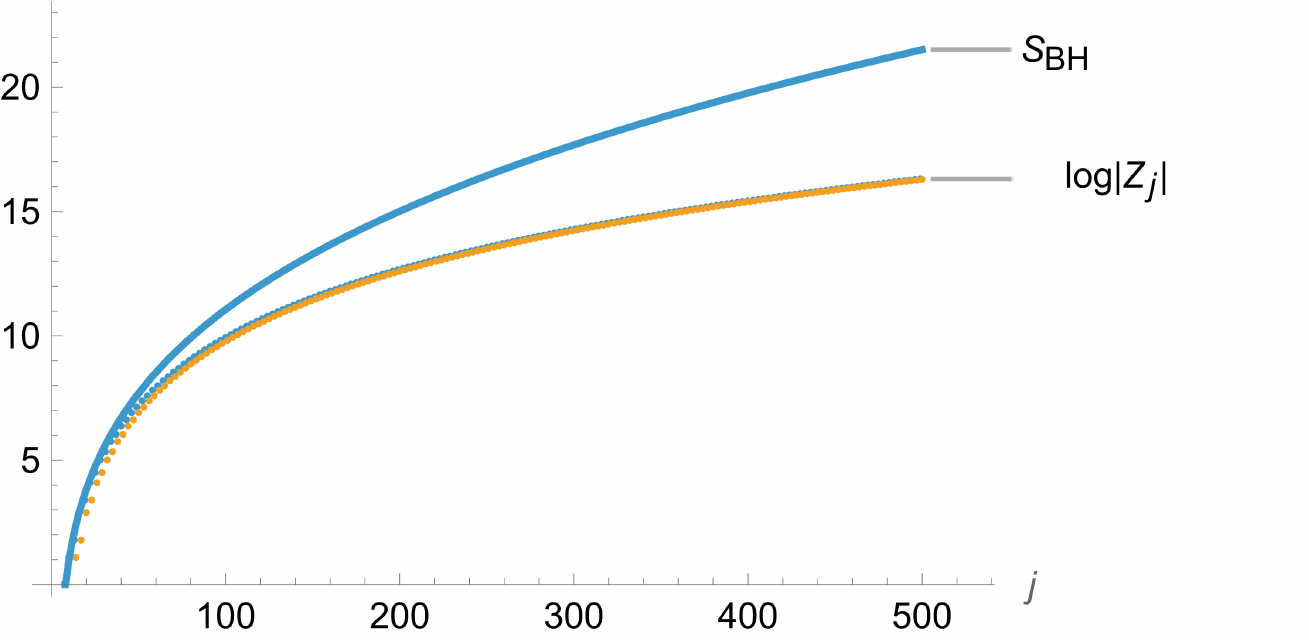}} \quad
  \subfloat[][$\mathfrak{n}=10$]
  {\includegraphics[width=.45\textwidth]{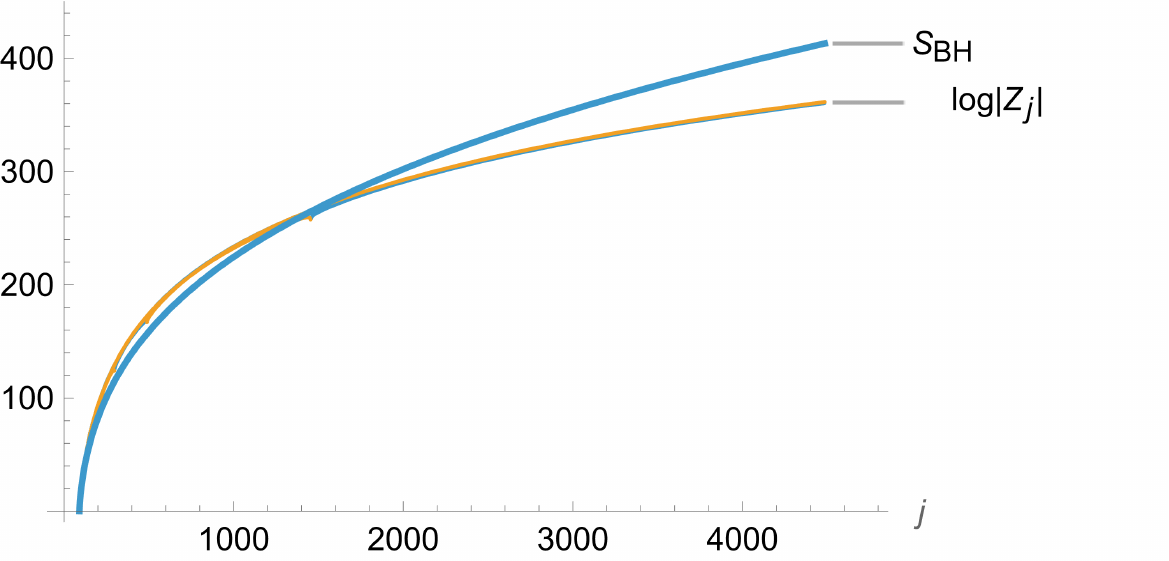}} \\
  \subfloat[][$\mathfrak{n}=20$]
  {\includegraphics[width=.45\textwidth]{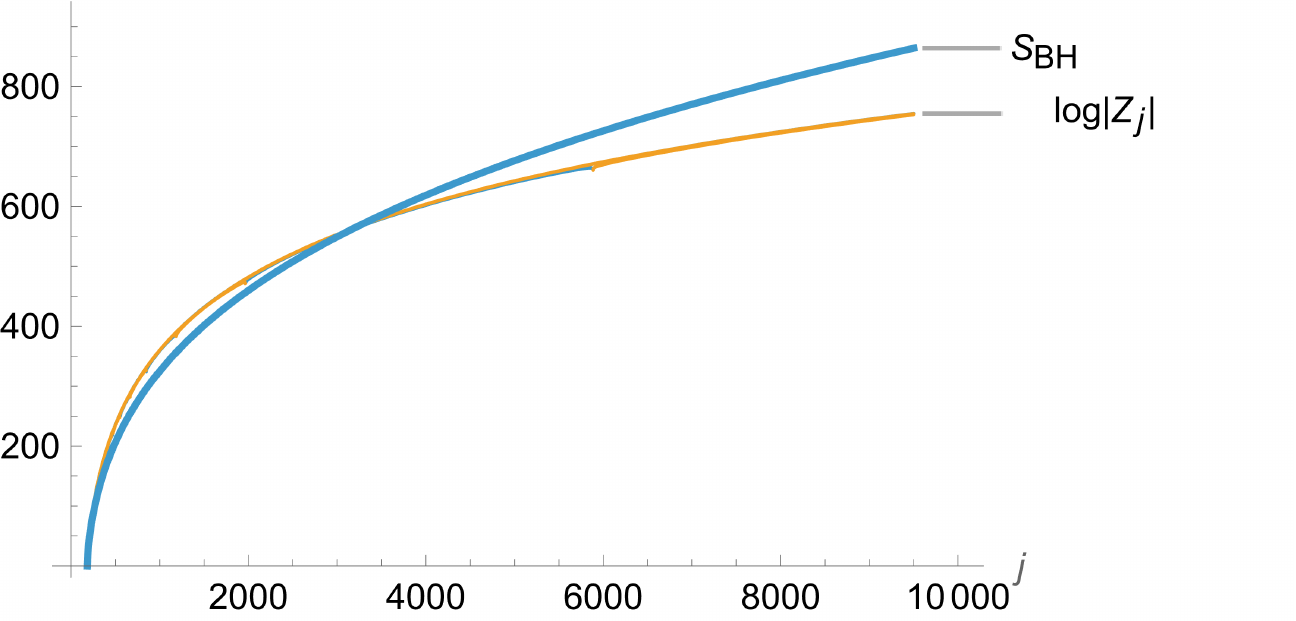}} \quad
  \subfloat[][$\mathfrak{n}=40$]
  {\includegraphics[width=.45\textwidth]{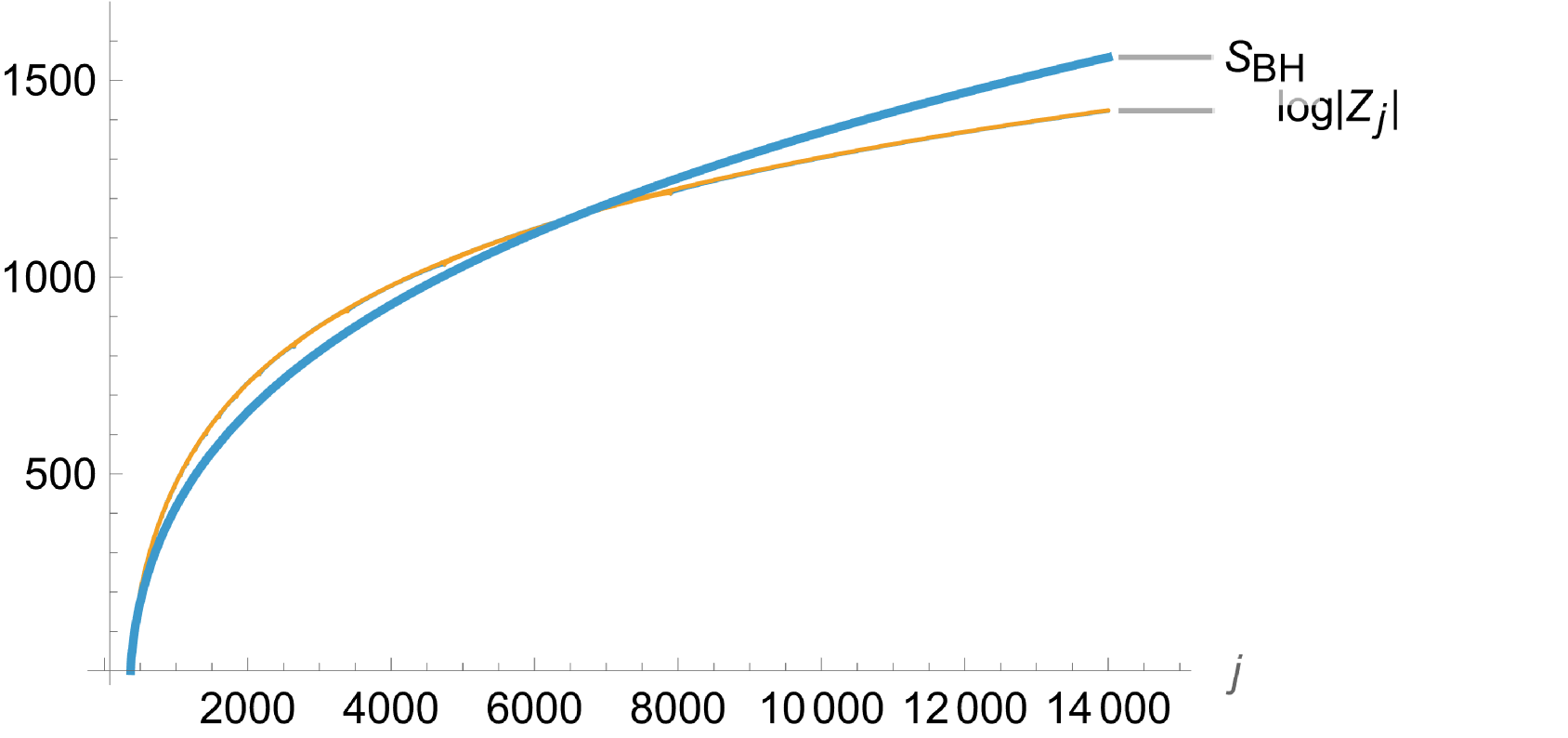}}
  \caption{Comparison between $\log|Z_j|$ and the entropy $S_{\text{BH}}$ of the dual dyonic black hole, for rank $N=2$ and different positive magnetic fluxes $\mathfrak{n}$. Different colors are associated with different signs of the coefficients.}
  \label{fig:dN2_S}
\end{figure}

\begin{figure}[ht]
  \centering
  \subfloat[][$N=2$]
  {\includegraphics[width=.45\textwidth]{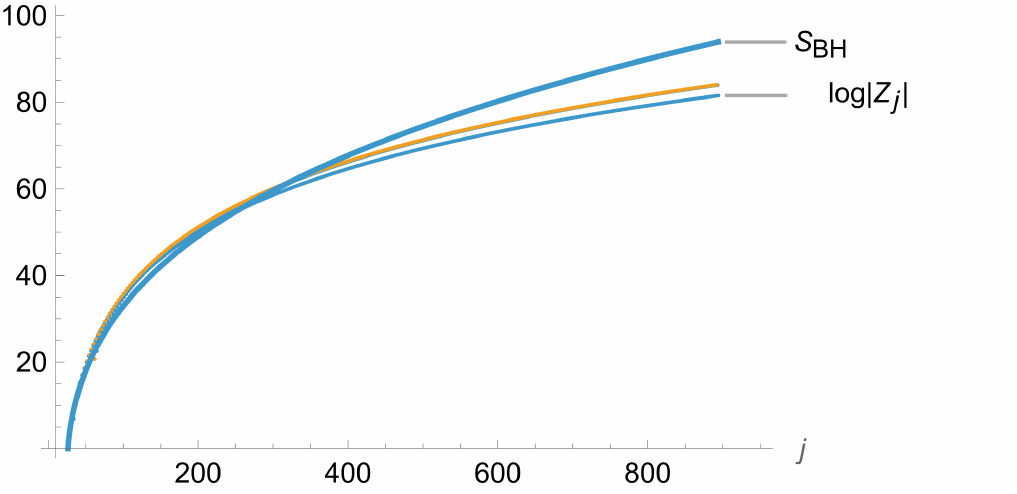}} \quad
  \subfloat[][$N=3$]
  {\includegraphics[width=.45\textwidth]{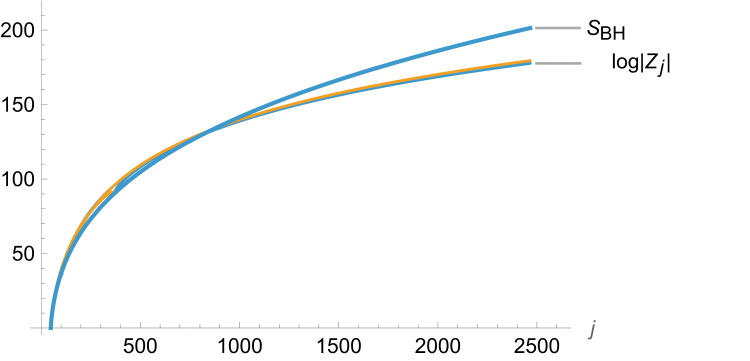}} \\
  \subfloat[][$N=4$]
  {\includegraphics[width=.45\textwidth]{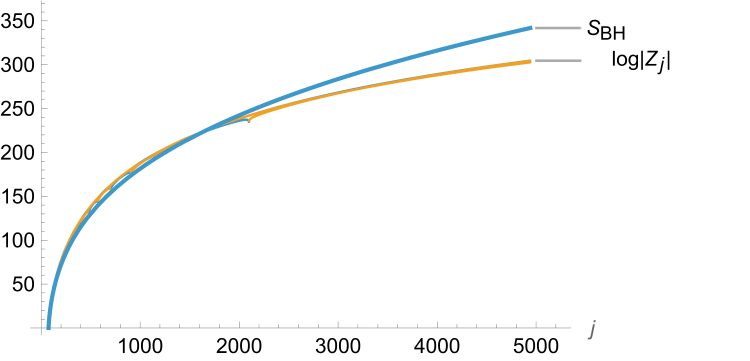}} \quad
  \subfloat[][$N=5$]
  {\includegraphics[width=.45\textwidth]{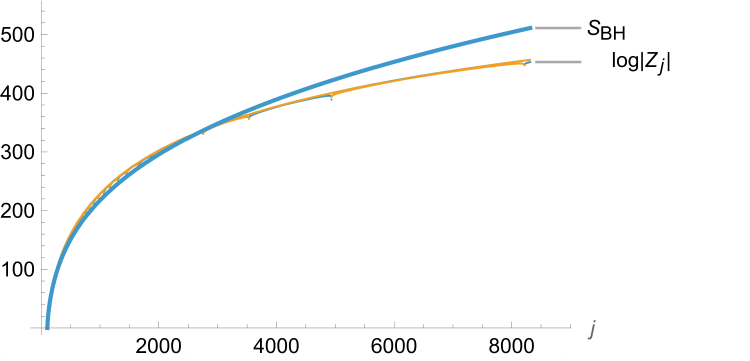}}
  \caption{Comparison between $\log|Z_j|$ and the entropy $S_{\text{BH}}$ of the dual dyonic black hole, for magnetic flux $\fn=3$ and different ranks $N$. Different colors are associated with different signs of the coefficients.}
  \label{fig:dN_n3_S}
\end{figure}

\begin{figure}[ht]
  \centering
  \includegraphics[width=.6\textwidth]{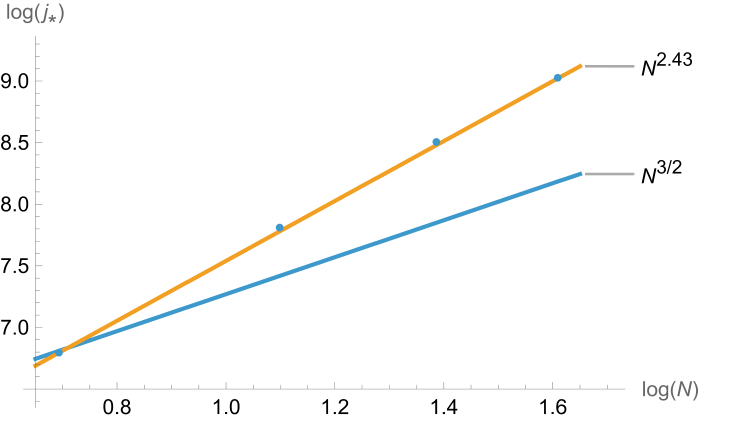}
  \caption{Position of $j_*$ vs.\ $N$ for $\fn=3$ and $N=2,3,4,5$}
  \label{fig:intersection}
\end{figure}

In figure \ref{fig:dN2_S} we first plot the comparison between the degeneracies and the entropy for rank $N=2$ and magnetic fluxes $\mathfrak{n}=1,10,20,40$, while in figure \ref{fig:dN_n3_S} we plot the same comparison but for increasing values of the rank of the gauge group, $N=2,3,4,5$, at fixed value of the magnetic flux, $\fn=3$.
In all these plots we can see that the curve formed by the dots corresponding to the degeneracies counted by the index stays above the expected entropy $S_{\text{BH}}$ until a certain charge $j_*$, then it crosses $S_{\text{BH}}$ and it remains below it. The value of the charge $j_*$ at which the curves intersect grows for increasing values of either the background magnetic flux or the rank, but the pattern does not change. This behavior is quite distinct from what is observed for the small-$N$ expansion of the unrefined superconformal index of $\ma N=4$ SYM \cite{Murthy:2020scj, Agarwal:2020zwm, Deddo:2025jrg}, whose curve tends to the entropy of the dual black hole for values of the charge $j \gg N^2$.  
However, the meaning of our charge $j$ from the point of view of the reduced one-dimensional quantum mechanics, and its mapping with the charges of the dual black hole, might deserve a more careful analysis. 
Moreover, as we mentioned above, our identification on the chemical potentials does not correspond to an identification on charges in the microcanonical ensemble. In the large-$N$ limit, symmetry may imply the dominance of the equal-charge sector. At finite $N$ there is no general reason for such dominance and the unequal-charge sectors might contribute as well. To gain further insight, it would be useful to consider a different identification of chemical potentials and magnetic fluxes. Furthermore, keeping two or more fugacities could reveal phases different from the black holes, such as the so-called dual dressed black holes \cite{Choi:2025lck, Choi:2024xnv}. Nevertheless, it is worth noticing that the intersection point is pushed to infinity faster than the scaling of the system. More in detail, while the electric charges scale as $\fq_a~\sim~N^{3/2}$ \cite{Benini:2016rke}, the charge $j_*$ of the intersection point grows with $N$ as depicted in figure~\ref{fig:intersection}. Finally, a remarkable feature of these plots is that in all of them both curves start from almost the same charge $j_0 \simeq j_v$.

An additional feature worth noticing is that the graph of the absolute values of the degeneracies $\log|Z_j|$ is given by a superposition of three plots, in which the bumps and the associated changes of sign are more evident. We report an example of this pattern in figure~\ref{fig:bumps}.
We suspect that this might follow from the identification of fugacities made in~\eqref{identifications}. The study of a more refined configuration could shed some light on this behavior.

For completeness, we also report some plots for negative magnetic fluxes.
\begin{figure}[ht]
  \centering
  \subfloat[][$\mathfrak{n}=-3$]
  {\includegraphics[width=.45\textwidth]{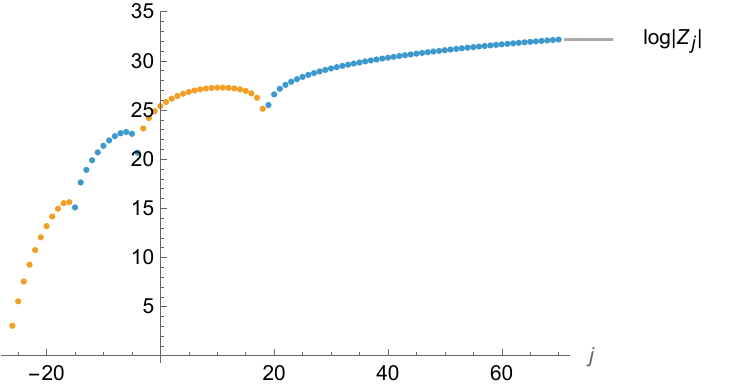}} \quad
  \subfloat[][$\mathfrak{n}=-8$]
  {\includegraphics[width=.45\textwidth]{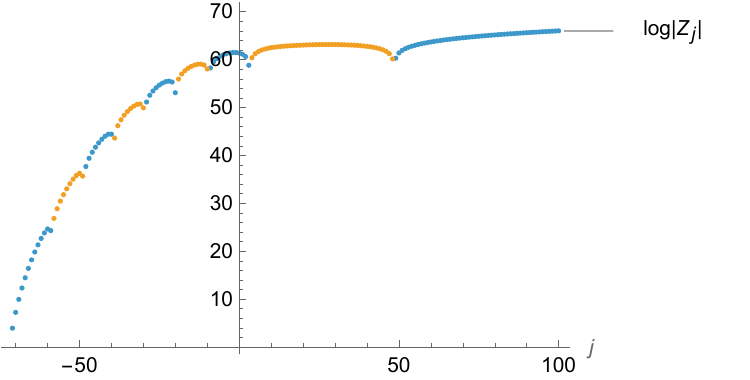}}
  \caption{Plots of the logarithm of the absolute value of the degeneracies $\log|Z_j|$ of the TTI, for rank $N=2$ and different negative magnetic fluxes $\mathfrak{n}$. Different colors are associated with different signs of the coefficients.}
  \label{fig:dN2m}
\end{figure}
We can easily notice some differences with respect to the plots with positive fluxes in figure~\ref{fig:dN2}. First of all, they always start from a negative charge $j_0$. Moreover, their overall shape is different and in the latter the bumps are clearly visible.

\section{Discussion}\label{sec:conclusion}

The main result of the present manuscript is the derivation of the exact expression of the ABJM topologically twisted index at finite rank, under specific identifications among the magnetic fluxes and the chemical potentials.
These results have been obtained by employing algebraic geometry techniques, both analytical and numerical, to solve the schematic problem of computing~\eqref{TTI:BAE-schem}.
The first approach involves the construction of the quotient ring associated with the ideal generated by the polynomial Bethe Ansatz equations. Working in this quotient ring, one can construct the companion matrices associated with the polynomials $P$ and $Q$ appearing in~\eqref{TTI:BAE-schem} and rephrase the sum over Bethe vacua as the trace of a product of companion matrices as in~\eqref{TTI:sum2trace}.
The other procedure requires first the numerical resolution of the BAEs, in this paper performed applying the homotopy continuation method, for specific values of the fugacities. These data are then fed into an algorithm that reconstructs the expression of the index, by exploiting some of its known features, such as its structure as a ratio of polynomials with integer coefficients and its invariance under inversion of the fugacities.
Under the identifications~\eqref{identifications}, we are able to solve analytically the BAEs for $N=2$ and to construct the ABJM index for generic magnetic flux $\fn$. In the cases $N=3,4,5$ we derived the expression of the index only for some fixed values of the flux, but we also provided a recurrence relation that allows to get the index for any value of $\fn$ when $N=3,4$.

We then compared our results with the expression obtained in the large-$N$ limit, with the same identifications of chemical potentials and magnetic fluxes, suitably rescaling the functions to eliminate their $N$ dependence. We observe that the finite-rank curves generally follow the overall trend of the large-$N$ one. However, at finite $N$ there are divergences coming from the zeros and the poles of the indices that we have computed, which do not appear in the large-$N$ expression. The appearance of these extra divergences deserves further investigation. 

Regarding the holographic interpretation of our results, it is known that in the large-$N$ limit, the TTI of ABJM allows to reproduce the entropy of certain classes of $\AdS_4$ black holes, both magnetic and dyonic. However, at small rank, quantum corrections are expected to become more relevant in the dual gravitational theory, as one moves away from the classical supergravity regime. For $\ma N=4$ Super Yang--Mills, it has been shown that the states counted by the superconformal index actually grow as the Bekenstein--Hawking entropy already at relatively small ranks, for large enough charges. We made a similar comparison by considering a twisted and mass-deformed ABJM theory, whose TTI, in the large-$N$ limit, reproduces the entropy of dyonic $\AdS_4$ black holes. The presence of electric charges allows us to perform an expansion similar to the one done for the superconformal index of $\ma N=4$ SYM. Nevertheless, the interpretation of the expansion of the TTI remains more subtle, due to the presence of background magnetic fluxes. With this caveat in mind, we plotted together the entropy of $\AdS_4$ dyonic black holes, with an appropriate identification of electric and magnetic charges, and the logarithm of the degeneracies counted by the TTI at each given ``charge'' $j$ (corresponding to a proper identification of the charges under R-symmetry), both for fixed rank $N=2$ and increasing positive values of the magnetic fluxes, and for rank $N=2,3,4,5$ and fixed positive magnetic flux. The entropy is computed from supergravity and adapted to finite $N$ by expressing Newton's constant as a function of it, using the holographic dictionary. From the plots we can observe that the degeneracies slightly exceed the entropy until a certain charge $j_*$ at which the two curves intersect, after which the entropy remains above the index. The value of the intersection charge grows as the magnetic flux and the rank increase, but the shape of the plot does not change. Remarkably, the two plots start from almost the same charge. To have a better understanding of the region of the plots after the intersection point,  it would be useful to consider different identifications of chemical potentials and magnetic fluxes. A further step, in the spirit of what was done for the superconformal index of $\ma N=4$ SYM \cite{Deddo:2025jrg} and of ABJM and ADHM theories \cite{Deddo:2026ktu}, would be to reproduce the analysis for a more refined case, in which two different chemical potentials are turned on. In our case, the dual black holes are static and we do not expect to find gray galaxies~\cite{Kim:2023sig, Bajaj:2024utv}, but nevertheless configurations similar to the dual dressed black holes \cite{Choi:2025lck, Choi:2024xnv} or different supersymmetric configurations \cite{Jones:2025gno} could contribute to the index.

Another open question concerns the different behavior of the Laurent expansions of the index for positive and negative magnetic fluxes. While for the latter the bumps that accompany the changes of sign are clearly visible, in the former case, they can be observed only if the expansion is separated for the components of $j$ that are congruent modulo 3. Moreover, the general behavior of the classes of curves is also different. We recall that the dual black holes have different constraints on the admissible values of the charges depending on the signs of the magnetic fluxes. On the field theory side, the large-$N$ expression of the index has the same expression for both positive and negative magnetic fluxes, while our small-$N$ derivation shows a different structure for the two classes. This observation deserves further investigation. A more refined analysis with different fugacities would allow to discover whether this is a general feature or if it strictly depends on the identification of chemical potentials that we are considering.

An additional analysis that deserves consideration regards the number and the nature of the solutions to the BAEs. The ABJM theory with $k=1$ is infrared dual to the 3d $\mr{U}(N)$ ADHM theory with one flavor~\cite{Kapustin:2010xq}, whose Bethe vacua have been studied in~\cite{Crew:2024fom,Peng:2026udd}. The Bethe Ansatz equations of ADHM are identified with those of an XXZ-type integrable model constructed from the quantum toroidal $\mathfrak{gl}_1$ algebra~\cite{Crew:2024fom,Peng:2026udd}, and the solutions to this system are in a one-to-one correspondence with the partitions of $N$. Building on the results of~\cite{Crew:2024fom}, the authors of~\cite{Peng:2026udd} numerically determined all the $p(N)$ ADHM physical Bethe vacua for $N\leq21$ and investigated their gravitational interpretation in the large-$N$ limit, proposing holographic duals for several classes of solutions.
The IR duality between ABJM and ADHM suggests that a similar analysis could be carried out also for the ABJM theory.
The results of this paper support the expectation that also the BAEs of ABJM admit $p(N)$ inequivalent physical solutions, as we showed explicitly for $N\leq5$. It would then be of great interest to investigate the existence of a possible map between the Bethe vacua of ADHM and those of ABJM and, ultimately, to connect the latter to the partitions of $N$. Furthermore, relevant insights into the physics at small rank could emerge from a study of the distribution of the Bethe vacua and their possible holographic interpretation as gravitational configurations, although this would probably require examining more refined configurations.

Finally, a useful tool for a finite-rank expansion of the TTI could be its giant graviton index. However, while the giant graviton expansion for the superconformal index of different three-dimensional superconformal field theories has already been studied \cite{Arai:2020uwd, Hayashi:2024aaf, Chen:2024erz, Deddo:2025lfm}, an analogous expansion for the topologically twisted index has not been constructed yet.

\acknowledgments
We would like to thank Yunfeng Jiang, Zhengwen Liu, Xuao Zhang, Yang Zhang, and Ziruo Zhang for many helpful discussions. This work is supported in part by the NSFC under grants No.~12375067 and No.~12547104. K.L. is supported in part by the BIMSA start-up fund and the Beijing
Natural Science Foundation International Scientist Project No.~IS25024. J.N. would like to thank the Niels Bohr International Academy (NBIA) for warm hospitality during the early stage of this work. F.F., A.S., and W.Z. would like to thank the Yau Center at Southeast University for warm hospitality in the intermediate stage of this work.

%%%%%%%%%%%%%%%%%%%%%%%%%%%%%%%%%%%%%%%%%%%%%%%%%%%%%%%%%%%%%%%%%%%%%%%%%%%
%%%%%%%%%%%%%%%%%%%%%%%%%%%%%%%%%%%%%%%%%%%%%%%%%%%%%%%%%%%%%%%%%%%%%%%%%%%

\appendix

%%%%%%%%%%%%%%%%%%%%%%%%%%%%%%%%%%%%%%%%%%%%%%%%%%%%%%%%%%%%%%%%%%%%%%%%%%%
%%%%%%%%%%%%%%%%%%%%%%%%%%%%%%%%%%%%%%%%%%%%%%%%%%%%%%%%%%%%%%%%%%%%%%%%%%%
\section{Sample piece of code}
\label{app:singular-code}

In this appendix we include a small piece of code for Singular that performs the computations of section~\ref{subsec:example}, in particular the construction of the Gr\"obner basis, of the standard monomials and of the companion matrices. For more involved calculations, different functions, more refined options or alternative strategies might be required.
\begin{lstlisting}
	ring r = (0,y),(x(1..2)),dp;
	ideal i = -y*x(1)-x(1)^2+x(2)+y*x(1)*x(2), x(1)-y*x(2)+y*x(1)*x(2)-x(2)^2, x(1)*x(2)-1;

	ideal gb = groebner(i);
	ideal sb = kbase(gb);

	poly P = (x(2)-y*x(1))*(x(1)-y*x(2))*(x(1)-x(2))^2;
	poly Ph = x(1)*x(2);
	poly Q = (y*x(1)^2+y*x(2)^2-3*x(1)*x(2)+y^2*x(1)*x(2))*x(1)^2*x(2)^2;
	poly Qh = (x(2)-y*x(1))*(x(1)-y*x(2));

	matrix MP = coeffs(reduce(sb*P,gb),sb);
	matrix MPh = coeffs(reduce(sb*Ph,gb),sb);
	matrix MQ = coeffs(reduce(sb*Q,gb),sb);
	matrix MQh = coeffs(reduce(sb*Qh,gb),sb);
\end{lstlisting}
The resulting matrices can then be printed and used to perform the rest of the computation.
Alternatively, including the library ``linalg'', it is possible to construct the inverse of a given matrix using the command \red{\texttt{inverse}}, while the library ``matrix'' allows us to compute any matrix power via \red{\texttt{power}}.

%%%%%%%%%%%%%%%%%%%%%%%%%%%%%%%%%%%%%%%%%%%%%%%%%%%%%%%%%%%%%%%%%%%%%%%%%%%
%%%%%%%%%%%%%%%%%%%%%%%%%%%%%%%%%%%%%%%%%%%%%%%%%%%%%%%%%%%%%%%%%%%%%%%%%%%

\bibliographystyle{JHEP-mod}
\bibliography{biblio-tti}

@article{Benini:2015noa,
    author = "Benini, Francesco and Zaffaroni, Alberto",
    title = "{A topologically twisted index for three-dimensional supersymmetric theories}",
    eprint = "1504.03698",
    archivePrefix = "arXiv",
    primaryClass = "hep-th",
    reportNumber = "IMPERIAL-TP-2015-FB-01",
    doi = "10.1007/JHEP07(2015)127",
    journal = "JHEP",
    volume = "07",
    pages = "127",
    year = "2015"
}

@article{Benini:2015eyy,
    author = "Benini, Francesco and Hristov, Kiril and Zaffaroni, Alberto",
    title = "{Black hole microstates in AdS$_{4}$ from supersymmetric localization}",
    eprint = "1511.04085",
    archivePrefix = "arXiv",
    primaryClass = "hep-th",
    reportNumber = "IMPERIAL-TP-2015-FB-03",
    doi = "10.1007/JHEP05(2016)054",
    journal = "JHEP",
    volume = "05",
    pages = "054",
    year = "2016"
}

@article{Closset:2016arn,
    author = "Closset, Cyril and Kim, Heeyeon",
    title = "{Comments on twisted indices in 3d supersymmetric gauge theories}",
    eprint = "1605.06531",
    archivePrefix = "arXiv",
    primaryClass = "hep-th",
    doi = "10.1007/JHEP08(2016)059",
    journal = "JHEP",
    volume = "08",
    pages = "059",
    year = "2016"
}

@article{Jiang:2017phk,
    author = "Jiang, Yunfeng and Zhang, Yang",
    title = "{Algebraic geometry and Bethe ansatz. Part I. The quotient ring for BAE}",
    eprint = "1710.04693",
    archivePrefix = "arXiv",
    primaryClass = "hep-th",
    doi = "10.1007/JHEP03(2018)087",
    journal = "JHEP",
    volume = "03",
    pages = "087",
    year = "2018"
}

@article{Hutsalyuk:2024saw,
    author = "Hutsalyuk, Arthur and Jiang, Yunfeng and Pozsgay, Balazs and Xu, Hefeng and Zhang, Yang",
    title = "{Exact spin correlators of integrable quantum circuits from algebraic geometry}",
    eprint = "2405.16070",
    archivePrefix = "arXiv",
    primaryClass = "quant-ph",
    doi = "10.21468/SciPostPhys.19.1.003",
    journal = "SciPost Phys.",
    volume = "19",
    number = "1",
    pages = "003",
    year = "2025"
}

@book{UAG:1998,
	author = "Cox, David A. and Little, John B. and O'Shea, Donal",
	title = "{Using Algebraic Geometry}",
	doi = "10.1007/978-1-4757-6911-1",
	publisher = "Springer",
	series = "Graduate Texts in Mathematics",
	volume = "185",
	year = "1998"
}

@book{INA:1993,
	author = "Stoer, Josef and Bulirsch, Roland",
	title = "{Introduction to Numerical Analysis}",
	doi = "10.1007/978-1-4757-2272-7",
	publisher = "Springer",
	isbn = "978-0-387-95452-3",
	series = "Texts in Applied Mathematics",
	volume = "12",
	year = "1993"
}

@misc{Singular441,
	author = "Decker, Wolfram and Greuel, Gert-Martin and Pfister, Gerhard and Sch{\"o}nemann, Hans",
	title = "{\sc Singular} {4-4-1} --- {A} computer algebra system for polynomial computations",
	year = "2025",
	howpublished = "\url{http://www.singular.uni-kl.de}"
}

@book{NSPSB:2013,
	author = "Bates, Daniel J. and Sommese, Andrew J. and Hauenstein, Jonathan D. and Wampler, Charles W.",
	title = "{Numerically Solving Polynomial Systems with Bertini}",
	doi = "10.1137/1.9781611972702",
	publisher = "Society for Industrial and Applied Mathematics",
	isbn = "978-1-61197-269-6",
	series = "Software, Environments, and Tools",
	year = "2013"
}

@book{NSSPAES:2005,
	author = "Sommese, Andrew J. and Wampler, Charles W.",
	title = "{The Numerical Solution of Systems of Polynomials Arising in Engineering and Science}",
	doi = "10.1142/5763",
	publisher = "World Scientific",
	isbn = "978-981-256-184-8",
	year = "2005"
}

@inproceedings{Breiding:2018,
	author = "Paul Breiding and Sascha Timme",
	title = {HomotopyContinuation.jl: A package for homotopy continuation in Julia},
	eprint = "1711.10911",
	archivePrefix = "arXiv",
	primaryClass = "cs.MS",
	doi = "10.1007/978-3-319-96418-8\_54",
	publisher = "Springer",
	isbn = "978-3-319-96418-8",
	booktitle = "Mathematical Software -- ICMS 2018",
	volume = "115",
	number = "9",
	pages = "458--465",
	year = "2018"
}

@article{Halmagyi:2013qoa,
    author = "Halmagyi, Nick",
    title = "{BPS Black Hole Horizons in N=2 Gauged Supergravity}",
    eprint = "1308.1439",
    archivePrefix = "arXiv",
    primaryClass = "hep-th",
    doi = "10.1007/JHEP02(2014)051",
    journal = "JHEP",
    volume = "02",
    pages = "051",
    year = "2014"
}

@article{Katmadas:2014faa,
    author = "Katmadas, Stefanos",
    title = "{Static BPS black holes in U(1) gauged supergravity}",
    eprint = "1405.4901",
    archivePrefix = "arXiv",
    primaryClass = "hep-th",
    doi = "10.1007/JHEP09(2014)027",
    journal = "JHEP",
    volume = "09",
    pages = "027",
    year = "2014"
}

@article{Halmagyi:2014qza,
    author = "Halmagyi, Nick",
    title = "{Static BPS black holes in AdS$_{4}$ with general dyonic charges}",
    eprint = "1408.2831",
    archivePrefix = "arXiv",
    primaryClass = "hep-th",
    doi = "10.1007/JHEP03(2015)032",
    journal = "JHEP",
    volume = "03",
    pages = "032",
    year = "2015"
}

@article{Benini:2016hjo,
    author = "Benini, Francesco and Zaffaroni, Alberto",
    editor = "Li, Si and Lian, Bong H. and Song, Wei and Yau, Shing-Tung",
    title = "{Supersymmetric partition functions on Riemann surfaces}",
    eprint = "1605.06120",
    archivePrefix = "arXiv",
    primaryClass = "hep-th",
    reportNumber = "SISSA-28-2016-FISI",
    doi = "10.1090/pspum/096",
    journal = "Proc. Symp. Pure Math.",
    volume = "96",
    pages = "13--46",
    year = "2017"
}

@article{Aharony:2008ug,
    author = "Aharony, Ofer and Bergman, Oren and Jafferis, Daniel Louis and Maldacena, Juan",
    title = "{N=6 superconformal Chern-Simons-matter theories, M2-branes and their gravity duals}",
    eprint = "0806.1218",
    archivePrefix = "arXiv",
    primaryClass = "hep-th",
    reportNumber = "WIS-12-08-JUN-DPP",
    doi = "10.1088/1126-6708/2008/10/091",
    journal = "JHEP",
    volume = "10",
    pages = "091",
    year = "2008"
}

@article{Benna:2009xd,
    author = "Benna, Marcus K. and Klebanov, Igor R. and Klose, Thomas",
    title = "{Charges of Monopole Operators in Chern-Simons Yang-Mills Theory}",
    eprint = "0906.3008",
    archivePrefix = "arXiv",
    primaryClass = "hep-th",
    reportNumber = "PUPT-2304",
    doi = "10.1007/JHEP01(2010)110",
    journal = "JHEP",
    volume = "01",
    pages = "110",
    year = "2010"
}

@article{Bashkirov:2010kz,
    author = "Bashkirov, Denis and Kapustin, Anton",
    title = "{Supersymmetry enhancement by monopole operators}",
    eprint = "1007.4861",
    archivePrefix = "arXiv",
    primaryClass = "hep-th",
    doi = "10.1007/JHEP05(2011)015",
    journal = "JHEP",
    volume = "05",
    pages = "015",
    year = "2011"
}

@article{Benini:2016rke,
    author = "Benini, Francesco and Hristov, Kiril and Zaffaroni, Alberto",
    title = "{Exact microstate counting for dyonic black holes in AdS4}",
    eprint = "1608.07294",
    archivePrefix = "arXiv",
    primaryClass = "hep-th",
    reportNumber = "SISSA-41-2016-FISI, SISSA 41/2016/FISI",
    doi = "10.1016/j.physletb.2017.05.076",
    journal = "Phys. Lett. B",
    volume = "771",
    pages = "462--466",
    year = "2017"
}

@article{Murthy:2020scj,
    author = "Murthy, Sameer",
    title = "{Growth of the $\frac {1} {16}$-BPS index in 4d $N=4$ supersymmetric Yang-Mills theory}",
    eprint = "2005.10843",
    archivePrefix = "arXiv",
    primaryClass = "hep-th",
    doi = "10.1103/PhysRevD.105.L021903",
    journal = "Phys. Rev. D",
    volume = "105",
    number = "2",
    pages = "L021903",
    year = "2022"
}

@article{Agarwal:2020zwm,
    author = "Agarwal, Prarit and Choi, Sunjin and Kim, Joonho and Kim, Seok and Nahmgoong, June",
    title = "{AdS black holes and finite N indices}",
    eprint = "2005.11240",
    archivePrefix = "arXiv",
    primaryClass = "hep-th",
    reportNumber = "QMUL-PH-20-11, SNUTP20-001, KIAS-P20020",
    doi = "10.1103/PhysRevD.103.126006",
    journal = "Phys. Rev. D",
    volume = "103",
    number = "12",
    pages = "126006",
    year = "2021"
}

@article{Strominger:1996sh,
    author = "Strominger, Andrew and Vafa, Cumrun",
    title = "{Microscopic origin of the Bekenstein-Hawking entropy}",
    eprint = "hep-th/9601029",
    archivePrefix = "arXiv",
    reportNumber = "HUTP-96-A002, RU-96-01",
    doi = "10.1016/0370-2693(96)00345-0",
    journal = "Phys. Lett. B",
    volume = "379",
    pages = "99--104",
    year = "1996"
}

@article{Cabo-Bizet:2018ehj,
    author = "Cabo-Bizet, Alejandro and Cassani, Davide and Martelli, Dario and Murthy, Sameer",
    title = "{Microscopic origin of the Bekenstein-Hawking entropy of supersymmetric AdS$_{5}$ black holes}",
    eprint = "1810.11442",
    archivePrefix = "arXiv",
    primaryClass = "hep-th",
    doi = "10.1007/JHEP10(2019)062",
    journal = "JHEP",
    volume = "10",
    pages = "062",
    year = "2019"
}

@article{Choi:2018hmj,
    author = "Choi, Sunjin and Kim, Joonho and Kim, Seok and Nahmgoong, June",
    title = "{Large AdS black holes from QFT}",
    eprint = "1810.12067",
    archivePrefix = "arXiv",
    primaryClass = "hep-th",
    reportNumber = "SNUTP18-005, KIAS-P18097",
    doi = "10.1007/s40042-026-01671-z",
    journal = "J. Korean Phys. Soc.",
    volume = "89",
    number = "7",
    pages = "697--729",
    year = "2026"
}

@article{Benini:2018ywd,
    author = "Benini, Francesco and Milan, Elisa",
    title = "{Black Holes in 4D $\mathcal{N}$=4 Super-Yang-Mills Field Theory}",
    eprint = "1812.09613",
    archivePrefix = "arXiv",
    primaryClass = "hep-th",
    reportNumber = "SISSA 56/2018/FISI",
    doi = "10.1103/PhysRevX.10.021037",
    journal = "Phys. Rev. X",
    volume = "10",
    number = "2",
    pages = "021037",
    year = "2020"
}

@article{Choi:2019zpz,
    author = "Choi, Sunjin and Hwang, Chiung and Kim, Seok",
    title = "{Quantum vortices, M2-branes and black holes}",
    eprint = "1908.02470",
    archivePrefix = "arXiv",
    primaryClass = "hep-th",
    reportNumber = "SNUTP18-003",
    doi = "10.1007/JHEP09(2024)096",
    journal = "JHEP",
    volume = "09",
    pages = "096",
    year = "2024"
}

@article{Nian:2019pxj,
    author = "Nian, Jun and Pando Zayas, Leopoldo A.",
    title = "{Microscopic entropy of rotating electrically charged AdS$_{4}$ black holes from field theory localization}",
    eprint = "1909.07943",
    archivePrefix = "arXiv",
    primaryClass = "hep-th",
    reportNumber = "LCTP-19-22",
    doi = "10.1007/JHEP03(2020)081",
    journal = "JHEP",
    volume = "03",
    pages = "081",
    year = "2020"
}

@article{David:2020ems,
    author = "David, Marina and Nian, Jun and Pando Zayas, Leopoldo A.",
    title = "{Gravitational Cardy Limit and AdS Black Hole Entropy}",
    eprint = "2005.10251",
    archivePrefix = "arXiv",
    primaryClass = "hep-th",
    reportNumber = "LCTP-20-09",
    doi = "10.1007/JHEP11(2020)041",
    journal = "JHEP",
    volume = "11",
    pages = "041",
    year = "2020"
}

@article{Chang:2013fba,
    author = "Chang, Chi-Ming and Yin, Xi",
    title = "{1/16 BPS states in $\mathcal N=$ 4 super-Yang-Mills theory}",
    eprint = "1305.6314",
    archivePrefix = "arXiv",
    primaryClass = "hep-th",
    doi = "10.1103/PhysRevD.88.106005",
    journal = "Phys. Rev. D",
    volume = "88",
    number = "10",
    pages = "106005",
    year = "2013"
}

@article{Chang:2024zqi,
    author = "Chang, Chi-Ming and Lin, Ying-Hsuan",
    title = "{Holographic covering and the fortuity of black holes}",
    eprint = "2402.10129",
    archivePrefix = "arXiv",
    primaryClass = "hep-th",
    month = "2",
    year = "2024"
}

@article{Belin:2025hsg,
    author = "Belin, Alexandre and Singh, Palash and Vadala, Rita and Zaffaroni, Alberto",
    title = "{Fortuity in ABJM}",
    eprint = "2512.04146",
    archivePrefix = "arXiv",
    primaryClass = "hep-th",
    doi = "10.1007/JHEP08(2026)028",
    journal = "JHEP",
    volume = "08",
    pages = "028",
    year = "2026"
}

@article{Behan:2025hbx,
    author = "Behan, Connor and de Gioia, Leonardo Pipolo",
    title = "{Two roads to fortuity in ABJM theory}",
    eprint = "2512.23603",
    archivePrefix = "arXiv",
    primaryClass = "hep-th",
    doi = "10.1007/JHEP06(2026)217",
    journal = "JHEP",
    volume = "06",
    pages = "217",
    year = "2026"
}

@article{Kim:2023sig,
    author = "Kim, Seok and Kundu, Suman and Lee, Eunwoo and Lee, Jaeha and Minwalla, Shiraz and Patel, Chintan",
    title = "{Grey Galaxies{\textquoteright} as an endpoint of the Kerr-AdS superradiant instability}",
    eprint = "2305.08922",
    archivePrefix = "arXiv",
    primaryClass = "hep-th",
    doi = "10.1007/JHEP11(2023)024",
    journal = "JHEP",
    volume = "11",
    pages = "024",
    year = "2023"
}

@article{Bajaj:2024utv,
    author = "Bajaj, Kabir and Kumar, Vipul and Minwalla, Shiraz and Mukherjee, Jyotirmoy and Rahaman, Asikur",
    title = "{Grey Galaxies in $AdS_5$}",
    eprint = "2412.06904",
    archivePrefix = "arXiv",
    primaryClass = "hep-th",
    reportNumber = "TIFR/TH/24-25",
    doi = "10.21468/SciPostPhys.20.6.178",
    journal = "SciPost Phys.",
    volume = "20",
    pages = "178",
    year = "2026"
}

@article{Closset:2023vos,
    author = "Closset, Cyril and Khlaif, Osama",
    title = "{Twisted indices, Bethe ideals and 3d $ \mathcal{N} $ = 2 infrared dualities}",
    eprint = "2301.10753",
    archivePrefix = "arXiv",
    primaryClass = "hep-th",
    doi = "10.1007/JHEP05(2023)148",
    journal = "JHEP",
    volume = "05",
    pages = "148",
    year = "2023"
}

@article{Liu:2018brz,
    author = "Liu, Zhengwen and Zhao, Xiaoran",
    title = "{Bootstrapping solutions of scattering equations}",
    eprint = "1810.00384",
    archivePrefix = "arXiv",
    primaryClass = "hep-th",
    reportNumber = "CP3-18-56, MCnet-18-27",
    doi = "10.1007/JHEP02(2019)071",
    journal = "JHEP",
    volume = "02",
    pages = "071",
    year = "2019"
}

@article{Hao:2013jqa,
    author = "Hao, Wenrui and Nepomechie, Rafael I. and Sommese, Andrew J.",
    title = "{Completeness of solutions of Bethe's equations}",
    eprint = "1308.4645",
    archivePrefix = "arXiv",
    primaryClass = "math-ph",
    reportNumber = "UMTG-277",
    doi = "10.1103/PhysRevE.88.052113",
    journal = "Phys. Rev. E",
    volume = "88",
    number = "5",
    pages = "052113",
    year = "2013"
}

@article{Crew:2024fom,
    author = "Crew, Samuel and Zhang, Daniel and Zhang, Ziruo",
    title = "{AdS$_{4}$ holography and the Hilbert scheme}",
    eprint = "2408.10313",
    archivePrefix = "arXiv",
    primaryClass = "hep-th",
    doi = "10.1007/JHEP10(2024)237",
    journal = "JHEP",
    volume = "10",
    pages = "237",
    year = "2024"
}

@article{Deddo:2025jrg,
    author = "Deddo, Evan and Pando Zayas, Leopoldo A. and Zhou, Wenjie",
    title = "{The superconformal index and black hole instabilities}",
    eprint = "2502.01614",
    archivePrefix = "arXiv",
    primaryClass = "hep-th",
    doi = "10.1007/JHEP05(2025)170",
    journal = "JHEP",
    volume = "05",
    pages = "170",
    year = "2025"
}

@article{Peng:2026udd,
    author = "Peng, Cheng and Zhang, Xuao and Zhang, Ziruo",
    title = "{Mapping AdS$_4$ quantum gravity via the Bethe Ansatz formula}",
    eprint = "2610.27097",
    archivePrefix = "arXiv",
    primaryClass = "hep-th",
    reportNumber = "USTC-ICTS/PCFT-26-75",
    month = "10",
    year = "2026"
}

@article{Hwang:2025hfs,
    author = "Hwang, Chiung and Lei, Chang and Tang, Yuezhang",
    title = "{M2-brane indices on Higgs vacua and black holes}",
    eprint = "2507.23764",
    archivePrefix = "arXiv",
    primaryClass = "hep-th",
    reportNumber = "USTC-ICTS/PCFT-25-32",
    doi = "10.1007/JHEP09(2026)051",
    journal = "JHEP",
    volume = "09",
    pages = "051",
    year = "2026"
}

@article{Chen:2024erz,
    author = "Chen, Heng-Yu and Dorey, Nick and Moriyama, Sanefumi and Mouland, Rishi and Sanli, Canberk",
    title = "{Giant gravitons and volume minimisation}",
    eprint = "2412.05357",
    archivePrefix = "arXiv",
    primaryClass = "hep-th",
    doi = "10.1007/JHEP08(2025)121",
    journal = "JHEP",
    volume = "08",
    pages = "121",
    year = "2025"
}

@article{Choi:2026faq,
    author = "Choi, Jaehyeok and Choi, Sunjin and Kim, Seok",
    title = "{Fortuity on the conifold}",
    eprint = "2609.19297",
    archivePrefix = "arXiv",
    primaryClass = "hep-th",
    month = "9",
    year = "2026"
}

@article{Choi:2025lck,
    author = "Choi, Sunjin and Jain, Diksha and Kim, Seok and Krishna, Vineeth and Kwon, Goojin and Lee, Eunwoo and Minwalla, Shiraz and Patel, Chintan",
    title = "{Supersymmetric grey galaxies, dual dressed black holes and the superconformal index}",
    eprint = "2501.17217",
    archivePrefix = "arXiv",
    primaryClass = "hep-th",
    reportNumber = "TIFR/TH/25-3, LCTP-25-02",
    doi = "10.21468/SciPostPhys.19.3.072",
    journal = "SciPost Phys.",
    volume = "19",
    number = "3",
    pages = "072",
    year = "2025"
}

@article{Choi:2024xnv,
    author = "Choi, Sunjin and Jain, Diksha and Kim, Seok and Krishna, Vineeth and Lee, Eunwoo and Minwalla, Shiraz and Patel, Chintan",
    title = "{Dual dressed black holes as the end point of the charged superradiant instability in $\mathcal{N} = 4$ Yang Mills}",
    eprint = "2409.18178",
    archivePrefix = "arXiv",
    primaryClass = "hep-th",
    reportNumber = "TIFR/TH/24-19, LCTP-24-17",
    doi = "10.21468/SciPostPhys.18.4.137",
    journal = "SciPost Phys.",
    volume = "18",
    number = "4",
    pages = "137",
    year = "2025"
}

@article{Chang:2022mjp,
    author = "Chang, Chi-Ming and Lin, Ying-Hsuan",
    title = "{Words to describe a black hole}",
    eprint = "2209.06728",
    archivePrefix = "arXiv",
    primaryClass = "hep-th",
    doi = "10.1007/JHEP02(2023)109",
    journal = "JHEP",
    volume = "02",
    pages = "109",
    year = "2023"
}

@article{Choi:2022caq,
    author = "Choi, Sunjin and Kim, Seok and Lee, Eunwoo and Park, Jaemo",
    title = "{The shape of non-graviton operators for SU(2)}",
    eprint = "2209.12696",
    archivePrefix = "arXiv",
    primaryClass = "hep-th",
    reportNumber = "KIAS-P22052",
    doi = "10.1007/JHEP09(2024)029",
    journal = "JHEP",
    volume = "09",
    pages = "029",
    year = "2024"
}

@article{Choi:2023znd,
    author = "Choi, Sunjin and Kim, Seok and Lee, Eunwoo and Lee, Siyul and Park, Jaemo",
    title = "{Towards quantum black hole microstates}",
    eprint = "2304.10155",
    archivePrefix = "arXiv",
    primaryClass = "hep-th",
    doi = "10.1007/JHEP11(2023)175",
    journal = "JHEP",
    volume = "11",
    pages = "175",
    year = "2023",
    note = "[Erratum: JHEP 03, 091 (2025)]"
}

@article{Budzik:2023vtr,
    author = "Budzik, Kasia and Murali, Harish and Vieira, Pedro",
    title = "{Following Black Hole States}",
    eprint = "2306.04693",
    archivePrefix = "arXiv",
    primaryClass = "hep-th",
    month = "6",
    year = "2023"
}

@article{Choi:2023vdm,
    author = "Choi, Jaehyeok and Choi, Sunjin and Kim, Seok and Lee, Jehyun and Lee, Siyul",
    title = "{Finite N black hole cohomologies}",
    eprint = "2312.16443",
    archivePrefix = "arXiv",
    primaryClass = "hep-th",
    reportNumber = "SNUTP23-002, KIAS-P23070, LCTP-23-20, SNUTP23-002; KIAS-P23070; LCTP-23-20;",
    doi = "10.1007/JHEP12(2024)029",
    journal = "JHEP",
    volume = "12",
    pages = "029",
    year = "2024"
}

@article{Choi:2025pqr,
    author = "Choi, Jaehyeok and Kim, Seunggyu",
    title = "{Fortuity and relevant deformation}",
    eprint = "2512.12674",
    archivePrefix = "arXiv",
    primaryClass = "hep-th",
    doi = "10.1007/JHEP07(2026)097",
    journal = "JHEP",
    volume = "07",
    pages = "097",
    year = "2026"
}

@article{Kim:2025vup,
    author = "Kim, Seok and Lee, Jehyun and Lee, Siyul and Oh, Hyunwoo",
    title = "{BPS phases and fortuity in higher spin holography}",
    eprint = "2511.03105",
    archivePrefix = "arXiv",
    primaryClass = "hep-th",
    doi = "10.1007/JHEP07(2026)218",
    journal = "JHEP",
    volume = "07",
    pages = "218",
    year = "2026"
}

@article{Amariti:2026lfc,
    author = "Amariti, Antonio and Salto, Riccardo and Toldo, Chiara",
    title = "{On Grey Galaxies and D3-branes on the Conifold}",
    eprint = "2609.38064",
    archivePrefix = "arXiv",
    primaryClass = "hep-th",
    month = "9",
    year = "2026"
}

@article{Kim:2026mch,
    author = "Kim, Seunggyu and Lee, Jehyun and Lee, Siyul and Song, Jaewon",
    title = "{Black hole cohomologies in N=4 SYM}",
    eprint = "2610.20340",
    archivePrefix = "arXiv",
    primaryClass = "hep-th",
    month = "10",
    year = "2026"
}

@article{Belin:2026glc,
    author = "Belin, Alexandre and Hosseini, Seyed Morteza and Singh, Palash and Vadala, Rita and Zaffaroni, Alberto",
    title = "{A New Entropy Puzzle in ABJM}",
    eprint = "2610.07135",
    archivePrefix = "arXiv",
    primaryClass = "hep-th",
    month = "10",
    year = "2026"
}

@article{Arai:2020uwd,
    author = "Arai, Reona and Fujiwara, Shota and Imamura, Yosuke and Mori, Tatsuya and Yokoyama, Daisuke",
    title = "{Finite-$N$ corrections to the M-brane indices}",
    eprint = "2007.05213",
    archivePrefix = "arXiv",
    primaryClass = "hep-th",
    reportNumber = "TIT/HEP-681",
    doi = "10.1007/JHEP11(2020)093",
    journal = "JHEP",
    volume = "11",
    pages = "093",
    year = "2020"
}

@article{Hayashi:2024aaf,
    author = "Hayashi, Hirotaka and Nosaka, Tomoki and Okazaki, Tadashi",
    title = "{M2-M5 giant graviton expansions}",
    eprint = "2409.13239",
    archivePrefix = "arXiv",
    primaryClass = "hep-th",
    doi = "10.1007/JHEP12(2024)109",
    journal = "JHEP",
    volume = "12",
    pages = "109",
    year = "2024"
}

@article{Deddo:2025lfm,
    author = "Deddo, Evan and Jayaprakash, Sabarenath and Liu, James T. and Pando Zayas, Leopoldo A.",
    title = "{Quantized giant gravitons as the periodic table of supersymmetric states: D3, M2 and M5}",
    eprint = "2509.18252",
    archivePrefix = "arXiv",
    primaryClass = "hep-th",
    reportNumber = "LITP-25-11",
    doi = "10.1007/JHEP05(2026)065",
    journal = "JHEP",
    volume = "05",
    pages = "065",
    year = "2026"
}

@article{Jones:2025gno,
    author = "Jones, Harold and Krishna, Vineeth and Larsen, Finn",
    title = "{Phases of supersymmetric ground states in AdS$_{4}$}",
    eprint = "2510.16274",
    archivePrefix = "arXiv",
    primaryClass = "hep-th",
    reportNumber = "LITP-25-13",
    doi = "10.1007/JHEP07(2026)174",
    journal = "JHEP",
    volume = "07",
    pages = "174",
    year = "2026"
}

@article{Kapustin:2010xq,
    author = "Kapustin, Anton and Willett, Brian and Yaakov, Itamar",
    title = "{Nonperturbative Tests of Three-Dimensional Dualities}",
    eprint = "1003.5694",
    archivePrefix = "arXiv",
    primaryClass = "hep-th",
    doi = "10.1007/JHEP10(2010)013",
    journal = "JHEP",
    volume = "10",
    pages = "013",
    year = "2010"
}

@article{LykkeJacobsen:2018nhn,
    author = "Lykke Jacobsen, Jesper and Jiang, Yunfeng and Zhang, Yang",
    title = "{Torus partition function of the six-vertex model from algebraic geometry}",
    eprint = "1812.00447",
    archivePrefix = "arXiv",
    primaryClass = "hep-th",
    reportNumber = "MPP-2018-291",
    doi = "10.1007/JHEP03(2019)152",
    journal = "JHEP",
    volume = "03",
    pages = "152",
    year = "2019"
}

@article{Bajnok:2020xoz,
    author = "Bajnok, Zoltan and Jacobsen, Jesper Lykke and Jiang, Yunfeng and Nepomechie, Rafael I. and Zhang, Yang",
    title = "{Cylinder partition function of the 6-vertex model from algebraic geometry}",
    eprint = "2002.09019",
    archivePrefix = "arXiv",
    primaryClass = "hep-th",
    reportNumber = "CERN-TH-2020-019, UMTG-303, USTC-ICTS/PCFT-20-04",
    doi = "10.1007/JHEP06(2020)169",
    journal = "JHEP",
    volume = "06",
    pages = "169",
    year = "2020"
}

@article{Jiang:2021krx,
    author = "Jiang, Yunfeng and Wen, Rui and Zhang, Yang",
    title = "{Exact quench dynamics from algebraic geometry}",
    eprint = "2109.10568",
    archivePrefix = "arXiv",
    primaryClass = "hep-th",
    reportNumber = "USTC-ICTS/PCFT-21-34",
    doi = "10.1103/PhysRevE.108.024128",
    journal = "Phys. Rev. E",
    volume = "108",
    number = "2",
    pages = "024128",
    year = "2023"
}

@article{Bohm:2022ata,
    author = {B{\"o}hm, Janko and Jacobsen, Jesper Lykke and Jiang, Yunfeng and Zhang, Yang},
    title = "{Geometric algebra and algebraic geometry of loop and Potts models}",
    eprint = "2202.02986",
    archivePrefix = "arXiv",
    primaryClass = "hep-th",
    reportNumber = "USTC-ICTS/PCFT-22-03",
    doi = "10.1007/JHEP05(2022)068",
    journal = "JHEP",
    volume = "05",
    pages = "068",
    year = "2022"
}

@article{Eghrari:2026hhq,
    author = "Eghrari, Ali and Fazzi, Marco and Krawczyk, Kuba",
    title = "{A polynomial method for solving the Bethe Ansatz equations}",
    eprint = "2612.11902",
    archivePrefix = "arXiv",
    primaryClass = "hep-th",
    month = "12",
    year = "2026"
}

@article{deMelloKoch:2024pcs,
    author = "de Mello Koch, Robert and Kim, Minkyoo and Kim, Seok and Lee, Jehyun and Lee, Siyul",
    title = "{Brane-fused black hole operators}",
    eprint = "2412.08695",
    archivePrefix = "arXiv",
    primaryClass = "hep-th",
    reportNumber = "SNUTP24-004",
    doi = "10.1007/JHEP07(2025)216",
    journal = "JHEP",
    volume = "07",
    pages = "216",
    year = "2025"
}

@article{Behan:2026her,
    author = "Behan, Connor and de Gioia, Leonardo Pipolo",
    title = "{Fortuitous ABJM Operators as Black Holes}",
    eprint = "2609.08052",
    archivePrefix = "arXiv",
    primaryClass = "hep-th",
    month = "9",
    year = "2026"
}

@article{deMelloKoch:2026cvn,
    author = "de Mello Koch, Robert and Duary, Sarthak and Kim, Minkyoo and Liu, Sinong",
    title = "{Fortuitous BMN Operators from Multiple Cores}",
    eprint = "2611.04722",
    archivePrefix = "arXiv",
    primaryClass = "hep-th",
    month = "11",
    year = "2026"
}

@article{Deddo:2026ktu,
    author = "Deddo, Evan and Geukens, Seppe and Pando Zayas, Leopoldo A. and Uhlemann, Christoph F. and Zhou, Wenjie",
    title = "{Dressed AdS$_4$ black holes in M-theory from the 3d superconformal index}",
    eprint = "2611.08618",
    archivePrefix = "arXiv",
    primaryClass = "hep-th",
    reportNumber = "LITP-26-22",
    month = "11",
    year = "2026"
}

@book{GF:1990,
	author = "Wilf, Herbert S.",
	title = "{Generatingfunctionology}",
	doi = "10.1016/C2013-0-11714-X",
	publisher = "Academic Press",
	isbn = "978-0-12-751955-5",
	year = "1990"
}

%%%%%%%%%%%%%%%%%%%%%%%%%%%%%%%%%%%%%%%%%%%%%%%%%%%%%%%%%%%%%%%%%%%%%%%%%%%
%%%%%%%%%%%%%%%%%%%%%%%%%%%%%%%%%%%%%%%%%%%%%%%%%%%%%%%%%%%%%%%%%%%%%%%%%%%

\end{document}